\documentclass[aps,prd,10pt,twocolumn,notitlepage,superscriptaddress,nofootinbib,numbers,floatfix]{revtex4-2}

\usepackage[utf8]{inputenc}
\usepackage[T1]{fontenc}
\usepackage{lmodern}
\usepackage{microtype}
\usepackage{amsmath,amssymb,amsfonts,mathrsfs}
\usepackage{bm}
\usepackage{graphicx}
\usepackage[dvipsnames]{xcolor}
\usepackage{etoolbox}
\usepackage{hyperref}
\hypersetup{colorlinks=true,citecolor=black,linkcolor=black,urlcolor=black,breaklinks=true}
\usepackage[capitalize]{cleveref}
\usepackage{tikz}
\usepackage{placeins}
\usepackage{lipsum}

\definecolor{lime}{HTML}{A6CE39}
\DeclareRobustCommand{\orcidicon}{%
  \begin{tikzpicture}
    \draw[lime, fill=lime] (0,0)
    circle [radius=0.16]
    node[white] {{\fontfamily{qag}\selectfont \tiny ID}};
    \draw[white, fill=white] (-0.0625,0.095)
    circle [radius=0.007];
  \end{tikzpicture}
  \hspace{-2mm}
}

\foreach \x in {A, ..., Z}{%
  \expandafter\xdef\csname orcid\x\endcsname{\noexpand\href{https://orcid.org/\csname orcidauthor\x\endcsname}{\noexpand\orcidicon}}
}

\newcommand\orcidJonathan{{\href{https://orcid.org/0000-0001-9291-0893}{\orcidicon}}}
\newcommand\orcidEdson{{\href{https://orcid.org/0000-0001-9929-5977}{\orcidicon}}}

\newcommand\orcidcelio{{\href{https://orcid.org/0000-0002-1266-2218}{\orcidicon}}}

\begin{document}

\title{Light through a colored thin shell: optical appearance of asymmetric wormholes in logarithmic nonlinear Yang--Mills theory}

\author{Jonathan A. Rebou\c{c}as\orcidJonathan\!\!}
\email{jalvesreboucas@ifce.edu.br}
\affiliation{Instituto Federal de Educa\c{c}\~ao, Ci\^encia e Tecnologia do Cear\'a (IFCE), Iguatu, CE, Brazil}

\author{Edson Otoniel\orcidEdson\!\!}
\email{edson.otoniel@ufca.edu.br}
\affiliation{Universidade Federal do Cariri (UFCA), Instituto de Forma\c{c}\~ao de Educadores - IFE,  R. Oleg\'ario Emidio de Araujo S/N, Brejo Santo - CE, 63.260-000 - Brazil}

\author{Celio R. Muniz\orcidcelio\!\!}
\email{celio.muniz@uece.br}
\affiliation{Universidade Estadual do Cear\'a (UECE), Faculdade de Educa\c{c}\~ao, Ci\^encias e Letras de Iguatu, Av. D\'ario Rabelo s/n, Iguatu - CE, 63.500-00 - Brasil}

\date{\today}

\begin{abstract}
The non-Abelian hair of colored black holes in nonlinear Yang--Mills theory decouples the two metric functions governing light, $-g_{tt}g_{rr}\neq 1$. We join two numerical exteriors of the logarithmic $SU(2)$ theory with different horizon radii at a transparent thin shell and image this reflection-asymmetric wormhole with moving gas in a thin disk on the observer's side, circular outside the innermost stable circular orbit and plunging inside. Critical impact parameters depend on $g_{tt}$ alone, but the logarithmic winding coefficient of the photon spheres also involves $g_{rr}$ and rises from unity to $1.30$--$1.59$, widening the higher-order images. Here only the observer on the smaller-horizon side receives a band of reflected rays; the hair barely alters its width but changes its content: for nonlinearity parameters $b=1$, $2$ and $100$, reflected rays do not return to the disk before their third crossing, so the face-on image shows a photon ring group instead of the hairless control's lensing band. For $b=1$ and sums over three disk crossings, the face-on image departs from the black-hole image only within the critical curve, where two rings reach $54$--$98\%$ of the peak intensity for three emission profiles, and inclination restores a lensing band in part of the upper image half; when plunging gas radiates, reflected rays supply up to $46\%$ of the integrated intensity at $80^{\circ}$ and raise the flux by up to $68\%$ over the black hole. The hair thus reorganizes the disk crossings of the returning light that distinguishes the wormhole from a black hole with the same exterior.
\end{abstract}

\maketitle

\section{Introduction}\label{sec:introduction}

Horizon-scale images of the supermassive black holes in M87 and at the center of the Milky Way~\cite{Akiyama2019First,Akiyama2022First} have made the optical appearance of compact objects an observable. Both images show a bright ring around a central brightness depression, a structure anticipated by calculations of the shadow of the black hole at the Galactic center~\cite{Falcke2000Viewing} and, much earlier, by the image of a black hole surrounded by a thin disk~\cite{Luminet1979Image}. The skeleton of such images is set by unstable circular photon orbits, which form photon spheres in static spherical spacetimes~\cite{Claudel2001Geometry} and map onto a critical curve on the image plane~\cite{Cunha2018Shadows,Perlick2022Calculating}. Rays that approach the critical curve circle the photon sphere a growing number of times and produce a sequence of increasingly demagnified images of the source, the lensing ring and the photon ring, whose subrings carry a universal interferometric signature~\cite{Gralla2019Black,Johnson2020Universal}.

The size of the dark region of an image is not fixed by the critical curve alone. For geometrically thin and optically thin disks, the brightness depression depends on where the emission ends and on how the light is shared among the direct image and the lensed images~\cite{Gralla2019Black,Chael2021Observing}. The emitting gas is commonly described by circular geodesics that end at the innermost stable circular orbit (ISCO)~\cite{Page1974Disk,Cunningham1975Effects}, and inside it by an inspiral that conserves the energy and angular momentum of that orbit~\cite{Mummery2022Inspirals}. An image therefore combines the geometry, through the paths of the rays, with the kinematics of the gas, through its frequency ratio, and with an emission profile whose inner edge may lie at the ISCO, at the photon sphere or closer to the center.

Because these features form outside the horizon, they also arise for horizonless objects, and imaging is one of the ways in which black holes can be distinguished from their mimickers~\cite{Cardoso2019Testing}. Wormholes are a natural class of such objects: traversable wormholes~\cite{Morris1988Wormholes} can reproduce several properties usually regarded as characteristic of black holes~\cite{Damour2007Wormholes}, and photon spheres on both sides of a throat can generate light rings beyond those of a black hole~\cite{Guerrero2022Light,Olmo2022New}. The cut-and-paste construction of thin-shell wormholes~\cite{Visser1989Traversable} offers a controlled realization, in which the exterior regions of known solutions are joined at a timelike hypersurface and the junction conditions~\cite{Israel1966} determine the stresses of the shell and its radial stability~\cite{Poisson1995Thin,Eiroa2004Linearized,Eiroa2008Stability,Garcia2012Generic}. It has been applied to seeds of very different origin, including magnetic black holes of nonlinear electrodynamics and black holes embedded in cosmic voids~\cite{Reboucas2026Exponential,Reboucas2026Voids}.

Joining two different exteriors gives a reflection-asymmetric thin-shell wormhole~\cite{Forghani2018Asymmetric}. Light that crosses the throat then meets the photon potential of the other side, and part of it is sent back to the observer, which produces double shadows and new critical structures~\cite{Wang2020Novel,Wielgus2020Reflection}; the linear stability of such configurations was examined in Ref.~\cite{Tsukamoto2021Linearization}. With a thin disk on the observer's side the returning rays add a lensing band and additional photon rings to the image~\cite{Peng2021Observational}, and related structures, among them the photon ring group, appear for shells built from Hayward, Bardeen and Horndeski black holes~\cite{Guo2023Optical,He2024Observational,Luo2024Observational}. Disks on both sides of a throat change wormhole images markedly~\cite{Paul2020Observational}, and in asymmetric shells they multiply the rings and reduce the central brightness depression~\cite{Macedo2026Multiphoton}. More recent studies have addressed how the return of light depends on the orientation of the shell and on the exterior that the observer does not see directly~\cite{Reboucas2026Orientation,Reboucas2026OneSided}, how a regularization of the exteriors modifies the images~\cite{Zhong2026Regularization}, how the winding of returning rays scales near reflection symmetry~\cite{Reboucas2026Strong}, and how, for symmetric shells, the inner edge of the illuminated region follows from the disk crossings that the rays admit~\cite{Reboucas2026Fractional}.

The exteriors joined in Refs.~\cite{Wang2020Novel,Wielgus2020Reflection,Peng2021Observational,Guo2023Optical,He2024Observational,Zhong2026Regularization,Reboucas2026Orientation} satisfy $g_{tt}g_{rr}=-1$, so that a single function governs both the turning points of light and the azimuth it sweeps. Black holes with non-Abelian hair do not share this property. The Einstein--Yang--Mills system admits particlelike solutions~\cite{BM1988} and colored black holes~\cite{VG1989,Bizon1990}, which are known only numerically and are reviewed in Ref.~\cite{VolkovGaltsov1999}. Their gauge field is not determined by a conserved charge, which makes them hairy black holes in the sense discussed for scalar fields in Ref.~\cite{Herdeiro2015Asymptotically}, and both families are unstable~\cite{Straumann1990,Straumann1990Colored,Zhou1991}. Nonlinear gauge Lagrangians modify these solutions: a logarithmic Abelian theory and a Born--Infeld non-Abelian theory have been coupled to gravity~\cite{Soleng1995Charged,Dyadichev2000Solitons}, and black holes of Born--Infeld, exponential and logarithmic Yang--Mills theories have been obtained in higher dimensions~\cite{Jahromi2023Nonlinear}. The colored black holes of the logarithmic $SU(2)$ theory~\cite{Muniz2026Colored} keep the nontrivial redshift function of the Einstein--Yang--Mills case, so that $-g_{tt}g_{rr}\neq 1$, and their admissibility depends on the hyperbolicity of the nonlinear gauge sector, a requirement that in nonlinear electrodynamics is expressed through the cones of effective metrics~\cite{Abalos2015Nonlinear,Reboucas2026Hyperbolic}.

The optics of black holes with Yang--Mills fields has been studied for metrics in closed form, such as higher-dimensional Einstein--Yang--Mills black holes~\cite{Guo2020Null}, black holes with a power Yang--Mills term~\cite{Luo2026Testing} and non-minimally coupled solutions illuminated by thin disks~\cite{Chen2026Geodesic}, and wormholes with Yang--Mills fields have been built from exact black holes in higher dimensions~\cite{Mazharimousavi2011Higher} and through a non-minimal coupling~\cite{Yuennan2025Traversable}. The strong-deflection expansion, in which the winding of rays near a photon sphere grows logarithmically, is available for metrics with independent $g_{tt}$ and $g_{rr}$~\cite{Bozza2002Gravitational,Tsukamoto2017Deflection}. To our knowledge, the optical appearance of thin-shell wormholes whose exteriors are colored black holes, with numerically known metric functions and $g_{tt}g_{rr}\neq -1$, has not been studied. In such a shell the redshift function does not move the photon spheres or the critical impact parameters, which depend on $g_{tt}$ alone, but it changes the azimuth swept by every ray, including the rays that turn back on the far side, and the radial velocity of the gas that plunges inside the ISCO.

In this work we construct a static, reflection-asymmetric thin-shell wormhole from two colored black holes of logarithmic Yang--Mills theory with the same nonlinearity parameter and different horizon radii, and we study its optical appearance for a moving thin disk on the observer's side. The gas follows circular geodesics outside the ISCO and plunges inside it, and three emission profiles, patterned on the thin-disk models of Ref.~\cite{Gralla2019Black}, place the inner edge of the emission at the ISCO, at the photon sphere and at the throat. We classify the rays by their behavior at the throat, locate the crossings of the disk through partial orbit numbers and transfer functions, and compute face-on and inclined images, which we compare with those of the colored black hole with the same exterior and, for the ray structure and the face-on images, with a hairless control built from Schwarzschild exteriors with the same horizon radii. This comparison separates the effect of the hair from that of the asymmetry and identifies the contributions of the returning light that distinguish the shell from a black hole.

This paper is organized as follows. Section~\ref{sec:background} summarizes the colored black holes of logarithmic Yang--Mills theory and the exteriors used here. Section~\ref{sec:shell} builds the asymmetric thin shell and states its hypotheses, and Sec.~\ref{sec:null} treats the null geodesics, the passage of light through the throat and the critical impact parameters. Section~\ref{sec:rays} classifies the rays and introduces the orbit numbers, and Sec.~\ref{sec:transfer} gives the transfer functions of the disk. Section~\ref{sec:gas} describes the moving gas, its frequency ratio and the emission profiles, and Sec.~\ref{sec:appearance} presents the face-on and inclined images for the three emission profiles. Section~\ref{sec:dependence} discusses the dependence on the nonlinearity parameter and the limiting cases, and Sec.~\ref{sec:conclusions} summarizes our conclusions.

\section{Colored black holes in logarithmic Yang--Mills theory}\label{sec:background}

The two exterior regions of the wormhole are taken from the static, spherically symmetric colored black holes of Einstein gravity coupled to an $SU(2)$ gauge field with a logarithmic Lagrangian~\cite{Muniz2026Colored}. This section collects the elements of that solution that enter the optical analysis and fixes the notation. The action is
\begin{equation}
I=\int d^{4}x\,\sqrt{-\det(g_{\mu\nu})}\left[\frac{R}{16\pi G}+\mathcal{L}(X)\right],
\label{eq:action}
\end{equation}
where $R$ is the Ricci scalar, $G$ is Newton's constant, and the matter Lagrangian depends on the gauge field only through the invariant $X$,
\begin{equation}
\mathcal{L}(X)=-\beta^{2}\ln\!\left(1+\frac{X}{\beta^{2}}\right),\qquad X=\frac{1}{4}F^{a}_{\mu\nu}F^{a\mu\nu}.
\label{eq:lagrangian}
\end{equation}
Here $F^{a}_{\mu\nu}$ is the field strength of the gauge potential $\mathcal{A}^{a}_{\mu}$, $\mathfrak{g}$ denotes the gauge coupling, and $\beta$ is a constant with the dimensions of a field strength that sets the scale at which the theory departs from the Yang--Mills Lagrangian. For $X\ll\beta^{2}$ one has $\mathcal{L}\to -X$, so the limit $\beta\to\infty$ returns the Einstein--Yang--Mills system and its colored black holes~\cite{VG1989,Bizon1990}, the black-hole counterparts of the Bartnik--McKinnon solitons~\cite{BM1988}; see Ref.~\cite{VolkovGaltsov1999} for a review. The nonlinearity enters the field equations through
\begin{equation}
P(X)\equiv-\frac{d\mathcal{L}}{dX}=\frac{1}{1+X/\beta^{2}},
\label{eq:pfun}
\end{equation}
which multiplies the field strength in the gauge equation $D_{\mu}(PF^{a\mu\nu})=0$, with $D_{\mu}$ the gauge-covariant derivative, and satisfies $0<P\leq 1$ for $X\geq 0$.

The metric is written as
\begin{equation}
\begin{split}
ds^{2}={}&-N(r)S^{2}(r)\,dt^{2}+\frac{dr^{2}}{N(r)}\\
&+r^{2}\left(d\theta^{2}+\sin^{2}\theta\,d\phi^{2}\right),
\end{split}
\label{eq:metric}
\end{equation}
with $N(r)=1-2Gm(r)/r$, where $m(r)$ is the mass function and $S(r)$ is normalized by $S\to 1$ as $r\to\infty$, so that $t$ is the proper time of static observers at infinity. The gauge field is purely magnetic and is described by a single radial amplitude $w(r)$,
\begin{equation}
\mathcal{A}=\frac{1-w(r)}{\mathfrak{g}}\left(\tau_{\phi}\,d\theta-\tau_{\theta}\sin\theta\,d\phi\right),
\label{eq:ansatz}
\end{equation}
where $\tau_{\theta}$ and $\tau_{\phi}$ are the $SU(2)$ generators along the angular directions of the spherical triad. The values $w=\pm 1$ correspond to the vacuum.

Lengths are measured in units of
\begin{equation}
\ell_{\rm EYM}=\frac{\sqrt{4\pi G}}{\mathfrak{g}},
\label{eq:units}
\end{equation}
and the strength of the nonlinearity is measured by the dimensionless parameter $b=\mathfrak{g}\beta\ell_{\rm EYM}^{2}$, with $b\to\infty$ the Einstein--Yang--Mills limit. From here on $r$, the mass function $Gm$ and every other length are expressed in units of $\ell_{\rm EYM}$, so that $N=1-2m/r$, and a prime denotes a derivative with respect to $r$. In these variables the invariant of Eq.~\eqref{eq:lagrangian}, rescaled by $\mathfrak{g}^{2}\ell_{\rm EYM}^{4}$, becomes
\begin{align}
X&=U+V,\label{eq:xred}\\
U&\equiv\frac{Nw'^{2}}{r^{2}},\qquad V\equiv\frac{(1-w^{2})^{2}}{2r^{4}},\label{eq:uv}
\end{align}
and $P=(1+X/b^{2})^{-1}$. The field equations reduce to three coupled ordinary differential equations~\cite{Muniz2026Colored},
\begin{align}
m'&=r^{2}b^{2}\ln\!\left(1+\frac{X}{b^{2}}\right),\label{eq:meq}\\
\frac{S'}{S}&=\frac{2Pw'^{2}}{r},\label{eq:seq}\\
\left(SNPw'\right)'&=\frac{SP}{r^{2}}\,w\left(w^{2}-1\right).\label{eq:weq}
\end{align}
No closed-form solution is known, and the exteriors are obtained numerically. Equation~\eqref{eq:seq} gives $S'\geq 0$ wherever $N>0$, so $S\leq 1$ outside the horizon and the function
\begin{equation}
A(r)\equiv N(r)S^{2}(r)
\label{eq:afun}
\end{equation}
differs from the inverse of the radial metric coefficient, $-g_{tt}g_{rr}=S^{2}\neq 1$. The two metric functions that govern the motion of light are therefore independent, in contrast with the metrics obeying $g_{tt}g_{rr}=-1$ for which the optical appearance of thin-shell wormholes has been studied~\cite{Wang2020Novel,Wielgus2020Reflection,Peng2021Observational,Guo2023Optical,He2024Observational,Zhong2026Regularization,Reboucas2026Orientation}.

A black hole has a regular event horizon at $r=r_{h}$, where $N(r_{h})=0$ and $N'(r_{h})>0$, and regularity determines the solution in terms of $r_{h}$ and the horizon amplitude $w_{h}\equiv w(r_{h})$. For given $(b,r_{h})$ the asymptotically flat solutions form a discrete family labeled by the number of zeros of $w$. We use the fundamental branch, on which $w_{h}>0$ and $w$ has a single zero, at $r=r_{0}$, before approaching the vacuum $w=-1$~\cite{Muniz2026Colored}. Far from the horizon,
\begin{equation}
w(r)=-1+\frac{c}{r}+\dots,\qquad m(r)=M-\frac{c^{2}}{r^{3}}+\dots,
\label{eq:tailw}
\end{equation}
\begin{equation}
\begin{split}
S(r)&=1-\frac{c^{2}}{2r^{4}}+\dots,\\
A(r)&=1-\frac{2M}{r}+\frac{c^{2}}{r^{4}}+\dots,
\end{split}
\label{eq:taila}
\end{equation}
where $M$ is the mass of the solution and $c$ is the amplitude of the gauge tail. The amplitude $c$ is not an independent charge, because it is fixed by $(b,r_{h})$ along the branch. The geometry is Schwarzschild at leading order, and the hair first appears in $A$ at order $r^{-4}$.

The static solutions are acceptable backgrounds only where the nonlinear gauge sector has a well-posed evolution. According to Ref.~\cite{Muniz2026Colored}, this requires the two functions
\begin{equation}
H_{r}=1-\frac{2PU}{b^{2}},\qquad H_{\perp}=1-\frac{P(U+2V)}{b^{2}}
\label{eq:hyper}
\end{equation}
to be positive. For $r_{h}=1$ both are positive throughout the exterior for $b=0.5$, $1$, $2$ and $100$, whereas $H_{\perp}$ becomes negative in a layer next to the horizon for $b=0.25$ and $b=0.1$~\cite{Muniz2026Colored}. We restrict the analysis to $b\geq 0.5$.

Equations~\eqref{eq:meq}--\eqref{eq:weq} are integrated outward from the horizon with an explicit eighth-order Runge--Kutta scheme, and $w_{h}$ is adjusted by shooting. Linearizing Eq.~\eqref{eq:weq} about the vacuum gives $\delta w''=2\,\delta w/r^{2}$, whose solutions are the tail $r^{-1}$ of Eq.~\eqref{eq:tailw} and a growing mode $r^{2}$. The combination $w'+(w+1)/r$ vanishes on the tail and is proportional to the amplitude of the growing mode, so the condition
\begin{equation}
w'(r_{\max})+\frac{w(r_{\max})+1}{r_{\max}}=0
\label{eq:robin}
\end{equation}
at a large radius $r_{\max}$ selects the asymptotically flat solution~\cite{Muniz2026Colored}. We use $r_{\max}=240$ with a relative tolerance of $10^{-12}$, and for $r>r_{\max}$ the metric is continued with the Schwarzschild form of mass $M$, the hair term of Eq.~\eqref{eq:taila} being below $10^{-8}$ there. Repeating the construction with $r_{\max}=120$ and a tolerance of $10^{-10}$ changes $w_{h}$ by less than $2\times 10^{-5}$ and $M$ by less than $3\times 10^{-6}$ in relative terms. For $r_{h}=1$ the values of $w_{h}$ and $r_{0}$ agree with those of Ref.~\cite{Muniz2026Colored} to the six digits given there, and the masses agree within $3\times 10^{-6}$.

Eight exteriors are used in this work, with $r_{h}=1$ and $1.3$ for each of $b=0.5$, $1$, $2$ and $100$. At fixed $r_{h}$ the mass grows with $b$, from $M=0.905$ to $0.937$ for $r_{h}=1$ and from $0.989$ to $1.004$ for $r_{h}=1.3$, so every colored exterior is heavier than the Schwarzschild black hole with the same horizon radius, whose mass is $r_{h}/2$. The margin of hyperbolicity is wider for the larger horizon: for $b=0.5$ the minimum of $H_{\perp}$ over the exterior is $0.09$ for $r_{h}=1$ and $0.40$ for $r_{h}=1.3$.

\section{Asymmetric thin-shell construction}\label{sec:shell}

Consider two exteriors of Sec.~\ref{sec:background} with the same $b$ and horizon radii $r_{h1}\leq r_{h2}$. Both belong to the same theory, with the same couplings $\mathfrak{g}$ and $\beta$, and therefore share the unit $\ell_{\rm EYM}$. Quantities of side $i=1,2$ carry the index $i$, as in $N_{i}$, $S_{i}$, $A_{i}$, $w_{i}$ and $M_{i}$. From each exterior we keep the region $\mathcal{M}_{i}=\{r\geq a\}$ with $a>r_{h2}$ and identify the two boundaries on the timelike hypersurface $\Sigma$ at $r=a$, following the cut-and-paste procedure~\cite{Visser1989Traversable} in its reflection-asymmetric form~\cite{Forghani2018Asymmetric}. The angular coordinates are identified across $\Sigma$, and $r$ is the areal radius on both sides, so the throat has area $4\pi a^{2}$ and $r$ increases away from it in $\mathcal{M}_{1}$ and in $\mathcal{M}_{2}$. Neither horizon belongs to the resulting manifold. On each side
\begin{equation}
ds_{i}^{2}=-A_{i}(r)\,dt_{i}^{2}+\frac{dr^{2}}{N_{i}(r)}+r^{2}\left(d\theta^{2}+\sin^{2}\theta\,d\phi^{2}\right),
\label{eq:sidemetric}
\end{equation}
with $A_{i}=N_{i}S_{i}^{2}$ and $t_{i}$ the proper time of static observers at the infinity of $\mathcal{M}_{i}$.

The first junction condition requires the metric induced on $\Sigma$ to be the same from both sides~\cite{Israel1966}. For a static shell this relates the two time coordinates to the proper time $\tau$ of observers at rest on the shell,
\begin{equation}
d\tau=\sqrt{A_{1}(a)}\,dt_{1}=\sqrt{A_{2}(a)}\,dt_{2},
\label{eq:tau}
\end{equation}
so that the times of the two asymptotic regions run at rates related by the constant
\begin{equation}
Z\equiv\sqrt{\frac{A_{2}(a)}{A_{1}(a)}}.
\label{eq:zdef}
\end{equation}
A reflection-symmetric shell has $Z=1$. In the configurations studied here $r_{h2}>r_{h1}$ gives $A_{2}(a)<A_{1}(a)$ and $Z<1$, which means that the throat lies deeper in the gravitational potential of $\mathcal{M}_{2}$ than in that of $\mathcal{M}_{1}$.

The second junction condition relates the jump of the extrinsic curvature across $\Sigma$ to the stress tensor of the shell~\cite{Israel1966}. With unit normals pointing away from the throat on both sides, the surface energy density of the static shell is
\begin{equation}
\sigma=-\frac{\sqrt{N_{1}(a)}+\sqrt{N_{2}(a)}}{4\pi G a},
\label{eq:sigma}
\end{equation}
with $a$ in physical units. It is negative, so the matter on the shell violates the weak energy condition, as in the static thin-shell wormholes of general relativity built by this procedure~\cite{Visser1989Traversable,Poisson1995Thin}; the Yang--Mills field that fills $\mathcal{M}_{1}$ and $\mathcal{M}_{2}$ has non-negative energy density and satisfies the null energy condition, since $\rho=b^{2}\ln(1+X/b^{2})$, $\rho+p_{r}=2PU$ and $\rho+p_{t}=P(U+2V)$ for its energy density $\rho$ and its radial and tangential pressures $p_{r}$ and $p_{t}$~\cite{Muniz2026Colored}. The tangential pressure of the shell and its radial stability~\cite{Poisson1995Thin,Garcia2012Generic,Tsukamoto2021Linearization} do not affect null geodesics and are not pursued here.

Two hypotheses of the construction concern the gauge field. First, on each side the Yang--Mills field is the one of the corresponding exterior solution, and no junction condition is imposed on the gauge potential. The amplitudes $w_{1}(a)$ and $w_{2}(a)$ then differ, by $0.044$ to $0.047$ in the configurations specified below. Ordinary surface color currents can support a discontinuity in the normal gauge flux, but do not generally account for a discontinuity of the tangential connection itself. A consistent description of the gauge-field interface is therefore left for future investigation. Second, the colored black holes of Einstein--Yang--Mills theory are unstable~\cite{Straumann1990Colored,Zhou1991}, an instability expected to persist at least for weak nonlinearity~\cite{Muniz2026Colored}, and the dynamical stability of the shell has not been established. The geometry is therefore treated as a static background for light propagation. Since light is described as a test field on null geodesics of the metric, the optical results depend on the shell only through $a$ and $Z$.

The horizon radii are $r_{h1}=1$ and $r_{h2}=1.3$, so that side 1 is the lighter one. The nonlinearity parameter takes the values $b=0.5$, $1$, $2$ and $100$, the last one being numerically indistinguishable from the Einstein--Yang--Mills limit at the precision quoted here. The throat is placed at $a=1.4$ in all cases. This radius lies outside both horizons and, as shown in Sec.~\ref{sec:null}, inside the photon spheres of both exteriors, which therefore remain in the manifold. It also keeps the gauge sector hyperbolic in the bulk of both sides: over $r\geq a$ the function $H_{r}$ exceeds $0.88$ and $H_{\perp}$ exceeds $0.42$ in every exterior, whereas over the full exterior $H_{\perp}$ comes as low as $0.09$ (Sec.~\ref{sec:background}). The shell thus removes the inner layer in which the gauge sector comes closest to losing hyperbolicity.

To separate the effect of the hair from that of the mismatch between the horizons, we use a hairless control built in the same way from two Schwarzschild exteriors, $N_{i}=1-r_{hi}/r$ and $S_{i}=1$, with the same horizon radii and the same throat radius. The Schwarzschild metric is the vacuum solution of the same theory, with $w=\pm 1$. Its two masses are $r_{hi}/2$, whereas the colored exteriors with the same horizon radii are heavier (Sec.~\ref{sec:background}).

\section{Null geodesics and critical impact parameters}\label{sec:null}

Light is treated as a test field minimally coupled to gravity, so its rays are null geodesics of the metric~\eqref{eq:sidemetric}. The characteristic cones of the nonlinear gauge perturbations, controlled by $H_{r}$ and $H_{\perp}$, play no role in its propagation. In nonlinear electrodynamics, by contrast, light is a perturbation of the nonlinear field itself, and its propagation is governed by the cones of two effective metrics that depend on the background field~\cite{Abalos2015Nonlinear,Reboucas2026Hyperbolic}. By spherical symmetry each ray stays in a plane through the center; in this section the polar coordinates are oriented so that this plane is $\theta=\pi/2$. With an affine parameter along the ray and a dot denoting the derivative with respect to it, the conserved energy and angular momentum on side $i$ are
\begin{equation}
E_{i}=A_{i}\,\dot{t}_{i},\qquad L=r^{2}\dot{\phi},
\label{eq:conserved}
\end{equation}
and the null condition becomes
\begin{equation}
S_{i}^{2}\,\dot{r}^{2}=E_{i}^{2}-\frac{L^{2}A_{i}}{r^{2}}.
\label{eq:radialnull}
\end{equation}
The impact parameter measured by the asymptotic observers of side $i$ is $\xi_{i}\equiv L/E_{i}$. Radial turning points satisfy $\xi_{i}^{-2}=\mathcal{V}_{i}(r)$, with the photon potential
\begin{equation}
\mathcal{V}_{i}(r)\equiv\frac{A_{i}(r)}{r^{2}}.
\label{eq:vph}
\end{equation}
A circular photon orbit sits at an extremum of $\mathcal{V}_{i}$, that is, at a radius $r_{{\rm ph},i}$ such that
\begin{equation}
r\,A_{i}'(r)=2A_{i}(r),
\label{eq:photonsphere}
\end{equation}
and the corresponding critical impact parameter is
\begin{equation}
\xi_{c,i}=\frac{r_{{\rm ph},i}}{\sqrt{A_{i}(r_{{\rm ph},i})}}.
\label{eq:xic}
\end{equation}
Each of the eight exteriors has a single solution of Eq.~\eqref{eq:photonsphere} outside the horizon, a maximum of $\mathcal{V}_{i}$, which defines an unstable photon sphere~\cite{Claudel2001Geometry,Perlick2022Calculating}. For all of them $r_{{\rm ph},i}>a$, as listed in Table~\ref{tab:optical} below, so $\mathcal{V}_{i}$ increases monotonically from the throat to the photon sphere on both sides.

The function $S_{i}$ does not affect the turning points or $\xi_{c,i}$, which depend on $A_{i}$ alone, but it enters the shape of the ray. Dividing Eq.~\eqref{eq:radialnull} by $\dot{\phi}^{2}$ gives
\begin{equation}
\left(\frac{dr}{d\phi}\right)^{2}=\frac{r^{4}}{S_{i}^{2}(r)}\left[\frac{1}{\xi_{i}^{2}}-\mathcal{V}_{i}(r)\right],
\label{eq:orbit}
\end{equation}
so that, at fixed $A_{i}$, a value $S_{i}<1$ decreases the azimuth swept per unit of areal radius. The instability of the photon sphere is characterized by the dimensionless coefficient
\begin{equation}
\gamma_{i}\equiv\frac{S_{i}(r_{{\rm ph},i})}{r_{{\rm ph},i}^{2}\sqrt{-\mathcal{V}_{i}''(r_{{\rm ph},i})/2}},
\label{eq:gamma}
\end{equation}
which equals the ratio between the angular frequency of the circular photon orbit, $1/\xi_{c,i}$, and its Lyapunov exponent with respect to $t_{i}$. As shown in Sec.~\ref{sec:rays}, $\gamma_{i}$ controls the logarithmic growth of the azimuth of rays that approach the photon sphere. For the Schwarzschild metric $\gamma=1$. The colored exteriors have $\gamma_{i}>1$, with values between $1.481$ and $1.589$ for $r_{h}=1$ and between $1.297$ and $1.337$ for $r_{h}=1.3$. In the strong-deflection limit $\gamma_{i}$ is the coefficient of the logarithmic term of the deflection angle~\cite{Bozza2002Gravitational}, in the form given in Ref.~\cite{Tsukamoto2017Deflection} for metrics with independent $g_{tt}$ and $g_{rr}$.

We now follow a ray across the shell, assuming that the shell is transparent and does not exchange energy or momentum with the light. An observer at rest on $\Sigma$ has four-velocity $A_{i}(a)^{-1/2}\partial_{t_{i}}$ and measures the photon frequency $E_{i}/\sqrt{A_{i}(a)}$. This locally measured frequency must be the same on both faces of the shell,
\begin{equation}
\frac{E_{1}}{\sqrt{A_{1}(a)}}=\frac{E_{2}}{\sqrt{A_{2}(a)}},
\label{eq:ematch}
\end{equation}
so that $E_{2}=ZE_{1}$. Because the angular coordinates are shared, $L$ is continuous, and the two impact parameters of the same ray are related by
\begin{equation}
\xi_{2}=\frac{\xi_{1}}{Z}.
\label{eq:ximatch}
\end{equation}
The angle $\vartheta$ between the ray and the radial direction in the rest frame of the shell obeys
\begin{equation}
\sin\vartheta=\frac{\xi_{i}\sqrt{A_{i}(a)}}{a},
\label{eq:incidence}
\end{equation}
which takes the same value for $i=1$ and $i=2$ by Eq.~\eqref{eq:ximatch}. The ray therefore crosses the throat without refraction, and only its asymptotic labels $E_{i}$ and $\xi_{i}$ change.

It is convenient to describe every ray with the labels of the observer who receives it. Let the observer be static at the infinity of side $o$, and let $f\neq o$ denote the far side. We normalize the affine parameter so that $E_{o}=1$ and write $\xi\equiv\xi_{o}$ for the impact parameter on the observer's image plane. Defining
\begin{equation}
\mathcal{Z}_{i}\equiv\sqrt{\frac{A_{i}(a)}{A_{o}(a)}},
\label{eq:zfactor}
\end{equation}
so that $\mathcal{Z}_{o}=1$, while $\mathcal{Z}_{f}=Z$ for $o=1$ and $\mathcal{Z}_{f}=1/Z$ for $o=2$, the photon energy on side $i$ is $E_{i}=\mathcal{Z}_{i}$ and Eq.~\eqref{eq:radialnull} takes the same form on both sides,
\begin{equation}
S_{i}^{2}\,\dot{r}^{2}=\mathcal{R}_{i}(r;\xi),\qquad \mathcal{R}_{i}(r;\xi)\equiv\mathcal{Z}_{i}^{2}-\frac{A_{i}(r)\,\xi^{2}}{r^{2}}.
\label{eq:radfun}
\end{equation}
The photon sphere of the far side then appears on the observer's image plane at $\xi=\mathcal{Z}_{f}\,\xi_{c,f}$, so that each observer has two critical impact parameters, $\xi_{c,o}$ and $\mathcal{Z}_{f}\,\xi_{c,f}$. Their ordering is decided by
\begin{equation}
\zeta\equiv\frac{Z\,\xi_{c,2}}{\xi_{c,1}},
\label{eq:zeta}
\end{equation}
which is the ratio $\mathcal{Z}_{f}\,\xi_{c,f}/\xi_{c,o}$ for the observer on side 1, the corresponding ratio for the observer on side 2 being $1/\zeta$. A reflection-symmetric shell has $\zeta=1$.

Table~\ref{tab:optical} collects the quantities that decide the path of a light ray. Its two rows are the colored shells and the Schwarzschild control, which share the horizon radii and the throat radius. At the four values of $b$ considered, each of the five optical quantities of the colored row increases with $b$, so that its interval runs from the value at $b=0.5$ to the value at $b=100$. The last two columns are read as follows for the observer on side 1, in anticipation of Sec.~\ref{sec:rays}: a ray with $\xi>\xi_{c,1}$ turns back outside the photon sphere of side 1, a ray with $Z\,\xi_{c,2}<\xi<\xi_{c,1}$ crosses the throat and is sent back by the potential barrier of side 2, and a ray with $\xi<Z\,\xi_{c,2}$ escapes to the infinity of side 2. For the observer on side 2 the two critical impact parameters are $\xi_{c,2}$ and $\xi_{c,1}/Z$, obtained from the last two columns on division by $Z$ at the same $b$.

\begin{table*}[t]
\caption{Optical parameters of the thin-shell wormholes with throat radius $a=1.4$, built from seed black holes with horizon radii $r_{h1}$ and $r_{h2}$, in units of $\ell_{\rm EYM}$: $r_{{\rm ph},1}$ and $r_{{\rm ph},2}$ are the photon-sphere radii of the two sides, $Z$ is the shell factor, and $\xi_{c,1}$ and $Z\,\xi_{c,2}$ are the two critical impact parameters of the observer on side 1, which bound the band of reflected rays. In the colored row $b$ runs from $0.5$ to $100$, and each interval gives the value at $b=0.5$ followed by the value at $b=100$. The Schwarzschild row is the hairless control.}
\label{tab:optical}
\begin{ruledtabular}
\begin{tabular}{lcccccccc}
Exteriors & $b$ & $r_{h1}$ & $r_{h2}$ & $r_{{\rm ph},1}$ & $r_{{\rm ph},2}$ & $Z$ & $\xi_{c,1}$ & $Z\,\xi_{c,2}$ \\
\hline
Colored & $0.5$--$100$ & $1$ & $1.3$ & $1.687$--$2.008$ & $2.121$--$2.212$ & $0.538$--$0.604$ & $3.694$--$4.202$ & $2.289$--$2.682$ \\
Schwarzschild & --- & $1$ & $1.3$ & $1.500$ & $1.950$ & $0.500$ & $2.598$ & $1.689$ \\
\end{tabular}
\end{ruledtabular}
\end{table*}

\begin{figure}[tbp]
\centering
\begin{minipage}{\columnwidth}
\centering
\includegraphics[width=\linewidth]{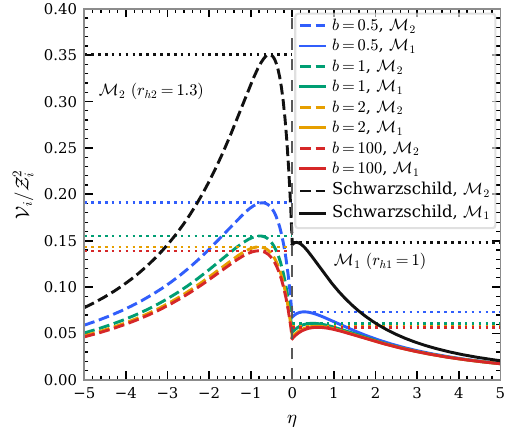}
\caption{Matched photon potential $\mathcal{V}_{i}/\mathcal{Z}_{i}^{2}$ of the observer on side 1 for the thin-shell wormholes with $r_{h1}=1$, $r_{h2}=1.3$ and $a=1.4$, as a function of the signed areal distance to the throat, $\eta=r-a$ on $\mathcal{M}_{1}$ (solid lines) and $\eta=a-r$ on $\mathcal{M}_{2}$ (dashed lines), with lengths in units of $\ell_{\rm EYM}$. The colors distinguish $b=0.5$, $1$, $2$ and $100$ and the Schwarzschild control. The vertical dashed line marks the throat, and the dotted segments mark the maximum of each branch on its own side, $\xi_{c,1}^{-2}$ on $\mathcal{M}_{1}$ and $(Z\,\xi_{c,2})^{-2}$ on $\mathcal{M}_{2}$.}
\label{fig:potential}
\end{minipage}
\end{figure}

The turning points of the two sides can be read from a single curve. By Eq.~\eqref{eq:radfun}, $\mathcal{R}_{i}$ vanishes where $\xi^{-2}=\mathcal{V}_{i}(r)/\mathcal{Z}_{i}^{2}$, and the rescaled potential $\mathcal{V}_{i}/\mathcal{Z}_{i}^{2}$ is continuous at the throat, because $A_{i}(a)/\mathcal{Z}_{i}^{2}=A_{o}(a)$ on both sides by Eq.~\eqref{eq:zfactor}. A ray of impact parameter $\xi$ is then a horizontal line of height $\xi^{-2}$ across the two sides, and it turns back where it meets the curve. Figure~\ref{fig:potential} shows this matched potential for the observer on side 1 as a function of the signed areal distance to the throat, $\eta\equiv r-a$ on $\mathcal{M}_{1}$ and $\eta\equiv a-r$ on $\mathcal{M}_{2}$.

In the five cases the matched potential increases away from the throat on both sides and has a single maximum on each, at the photon spheres of Table~\ref{tab:optical}. The maximum of $\mathcal{M}_{2}$ is the higher one, by the factor $\zeta^{-2}$, which lies between $2.46$ and $2.60$ in the colored shells and equals $2.37$ in the control. The horizontal lines between the two dotted levels of a given color are the rays with $Z\,\xi_{c,2}<\xi<\xi_{c,1}$: they pass above the barrier of $\mathcal{M}_{1}$, cross the throat and meet the inner slope of the barrier of $\mathcal{M}_{2}$. Lines above the higher level meet no barrier, and lines below the lower one are stopped outside the photon sphere of $\mathcal{M}_{1}$.

The two barriers differ in how far they rise above the throat. On $\mathcal{M}_{1}$ the throat lies close to the photon sphere, at a distance $r_{{\rm ph},1}-a$ between $0.29$ and $0.61$ in the colored shells and of $0.10$ in the control, and the maximum exceeds the value at the throat by $8\%$ for $b=0.5$, by $28\%$ for $b=100$ and by less than $2\%$ in the control. On $\mathcal{M}_{2}$ the potential grows by a factor of $2.8$ to $3.1$ between the throat and the maximum, and of $2.4$ in the control. Since the value at the throat lies below the lower dotted level, the inner slope of $\mathcal{M}_{2}$ covers the whole interval between the two levels, and it is on this slope that the reflected rays of Sec.~\ref{sec:rays} have their turning points.

Increasing $b$ lowers the whole profile and moves the two maxima away from the throat. Most of the change takes place between $b=0.5$ and $b=1$, where the two critical levels drop by $17\%$ and $19\%$; the curves for $b=2$ and $b=100$ differ by $2\%$ and $3\%$ at the maxima and are barely distinguishable on the scale of the figure. The lowering is strongest at the throat, where $A_{1}(a)$ decreases from $0.133$ to $0.087$, mostly through the redshift function, $S_{1}(a)$ going from $0.85$ to $0.74$. Away from the throat the solid branches of the colored shells nearly coincide, since the exteriors differ little there, whereas the dashed branches stay apart because of the factor $Z^{-2}$, which decreases from $3.45$ to $2.74$ as $b$ increases. The Schwarzschild control lies above all the colored curves, by a factor between $2.0$ and $2.6$ at the maximum of $\mathcal{M}_{1}$ and between $1.8$ and $2.5$ at that of $\mathcal{M}_{2}$, in line with its smaller masses at the same horizon radii (Sec.~\ref{sec:shell}), and the colored profile closest to it is that of $b=0.5$. The hair thus changes the scale of the two barriers much more than their ratio, and it is this ratio that fixes the relative width of the band of reflected rays.

\section{Ray classes and orbit numbers}\label{sec:rays}

Rays are traced backward from the observer into the geometry. Since $\mathcal{V}_{i}$ grows monotonically from the throat to the photon sphere and decreases beyond it, a ray with impact parameter $\xi$ belongs to one of three classes.

\emph{Scattered rays}, $\xi>\xi_{c,o}$, have a turning point $r_{t}>r_{{\rm ph},o}$, where $\mathcal{R}_{o}(r_{t};\xi)=0$, and return to the infinity of the observer's side without reaching the throat. They are identical to the scattered rays of the black hole with the same exterior.

\emph{Transmitted rays}, $\xi<\min(\xi_{c,o},\mathcal{Z}_{f}\,\xi_{c,f})$, reach the throat, enter the far side and escape to its infinity, because $\mathcal{R}_{f}>0$ for all $r\geq a$.

\emph{Reflected rays}, $\mathcal{Z}_{f}\,\xi_{c,f}<\xi<\xi_{c,o}$, cross the throat, meet a turning point $r_{t}$ with $a<r_{t}<r_{{\rm ph},f}$ on the inner slope of the far photon potential, come back through the throat and escape to the infinity of the observer's side. This class, which has no analog in a black hole or in a reflection-symmetric wormhole, is the one identified in Refs.~\cite{Wang2020Novel,Wielgus2020Reflection} and imaged with thin disks in Refs.~\cite{Peng2021Observational,Guo2023Optical,He2024Observational,Luo2024Observational,Macedo2026Multiphoton}, and it exists only when $\mathcal{Z}_{f}\,\xi_{c,f}<\xi_{c,o}$.

For the observer on side 1 the reflected rays fill the band
\begin{equation}
\zeta\,\xi_{c,1}<\xi<\xi_{c,1},
\label{eq:band}
\end{equation}
which requires $\zeta<1$ and has the relative width $W\equiv 1-\zeta$. For the observer on side 2 the band would be $\xi_{c,2}/\zeta<\xi<\xi_{c,2}$ and requires $\zeta>1$. Hence, whenever $\zeta\neq 1$, exactly one of the two observers has a band of reflected rays. In all the configurations considered here, colored or hairless, $\zeta<1$, since $Z\,\xi_{c,2}<\xi_{c,1}$ in Table~\ref{tab:optical}: the observer on the lighter side sees the band, while for the observer on side 2 every ray with $\xi<\xi_{c,2}$ is transmitted, since it reaches side 1 with $\xi_{1}=Z\xi<\zeta\,\xi_{c,1}<\xi_{c,1}$. The same dependence of the return on the orientation of the shell was found for shells joining quantum-improved Schwarzschild exteriors~\cite{Reboucas2026Orientation}. The band has $W$ between $0.362$ and $0.380$ in the colored shells and $W=0.350$ in the control.

The azimuth swept by a ray follows from Eq.~\eqref{eq:orbit}, written in terms of $\xi$ with the help of Eq.~\eqref{eq:radfun}. Between two radii $r_{-}<r_{+}$ of side $i$ that are not separated by a turning point it is
\begin{equation}
\Theta_{i}(r_{-},r_{+};\xi)\equiv\int_{r_{-}}^{r_{+}}\frac{\xi\,S_{i}(r)\,dr}{r^{2}\sqrt{\mathcal{R}_{i}(r;\xi)}}.
\label{eq:theta}
\end{equation}
Let $\psi$ be the azimuth accumulated along the backward ray, measured in its orbital plane from the direction of the observer. The total azimuth of the scattered, transmitted and reflected rays is, in this order,
\begin{align}
\psi_{\rm tot}&=2\,\Theta_{o}(r_{t},\infty;\xi),\label{eq:psiscat}\\
\psi_{\rm tot}&=\Theta_{o}(a,\infty;\xi)+\Theta_{f}(a,\infty;\xi),\label{eq:psitrans}\\
\psi_{\rm tot}&=2\,\Theta_{o}(a,\infty;\xi)+2\,\Theta_{f}(a,r_{t};\xi),\label{eq:psirefl}
\end{align}
and the orbit number is defined as in Ref.~\cite{Gralla2019Black},
\begin{equation}
n(\xi)\equiv\frac{\psi_{\rm tot}}{2\pi},
\label{eq:orbitnumber}
\end{equation}
so that an undeflected ray has $n=1/2$.

The orbit number diverges logarithmically at the two critical impact parameters. Near a photon sphere, $\mathcal{R}_{i}$ is quadratic in $r-r_{{\rm ph},i}$ at the critical impact parameter, and Eq.~\eqref{eq:theta} shows that each passage of the ray through the photon sphere, as well as each reflection just outside or just inside it, contributes $-\gamma_{i}\ln|\xi/\xi_{*}-1|$ to the azimuth, where $\xi_{*}$ is the critical value on the observer's image plane. Counting the passages gives
\begin{equation}
n(\xi)\simeq-\frac{p\,\gamma_{i}}{2\pi}\ln\left|\frac{\xi}{\xi_{*}}-1\right|+\text{const},
\label{eq:nedge}
\end{equation}
with $p=1$ and $\gamma_{i}=\gamma_{o}$ for scattered rays at $\xi_{*}=\xi_{c,o}$, $p=1$ and $\gamma_{i}=\gamma_{f}$ on both sides of $\xi_{*}=\mathcal{Z}_{f}\,\xi_{c,f}$, and $p=2$ and $\gamma_{i}=\gamma_{o}$ at the upper edge of the reflected band, where the ray passes the photon sphere of the observer's side on the way in and on the way out. When there is no reflected band, the rays just below $\xi_{c,o}$ are transmitted and $p=1$. At the two edges of the band~\eqref{eq:band} the quadratures of Eq.~\eqref{eq:psirefl} reproduce the slopes $2\gamma_{1}/2\pi$ and $\gamma_{2}/2\pi$ to better than $0.1\%$ in all configurations. Since $\gamma_{i}>1$ for the colored exteriors, the orbit number grows faster near the critical curves than in the Schwarzschild case. Logarithmic expansions of the azimuth of reflected rays about the two photon-sphere maxima have been developed for nearly symmetric shells joining Schwarzschild exteriors~\cite{Reboucas2026Strong}.

The role of the orbit number in the image depends on where the light is emitted. The emitting matter is a geometrically thin and optically thin disk in the equatorial plane $\theta=\pi/2$ of the observer's side, extending over $r\geq a$, and the far side contains no emitting matter. Because the angular coordinates are identified across the shell, the equatorial plane continues through the throat into the far side. A ray can meet this plane several times, on either side of the throat, and it collects radiation only at the crossings that lie on the observer's side. The observer is first placed on the polar axis of side $o$, so that the disk is seen face-on; inclined observers are treated in Sec.~\ref{sec:inclined}. Every ray then lies in a plane that contains the axis, and it meets the equatorial plane whenever the accumulated azimuth equals
\begin{equation}
\psi_{j}=\frac{(2j-1)\pi}{2},\qquad j=1,2,\dots
\label{eq:faceon}
\end{equation}
The number of crossings of the plane by a ray is therefore the largest integer not exceeding $2n(\xi)+1/2$, and the number of crossings of the disk is smaller when some of them fall on the far side. With the classification of Ref.~\cite{Gralla2019Black}, rays with $n<3/4$ are direct, those with $3/4<n<5/4$ form the lensing ring and those with $n>5/4$ form the photon ring.

\begin{figure*}[tbp]
\begin{minipage}{\textwidth}
\centering
\includegraphics[width=0.84\linewidth]{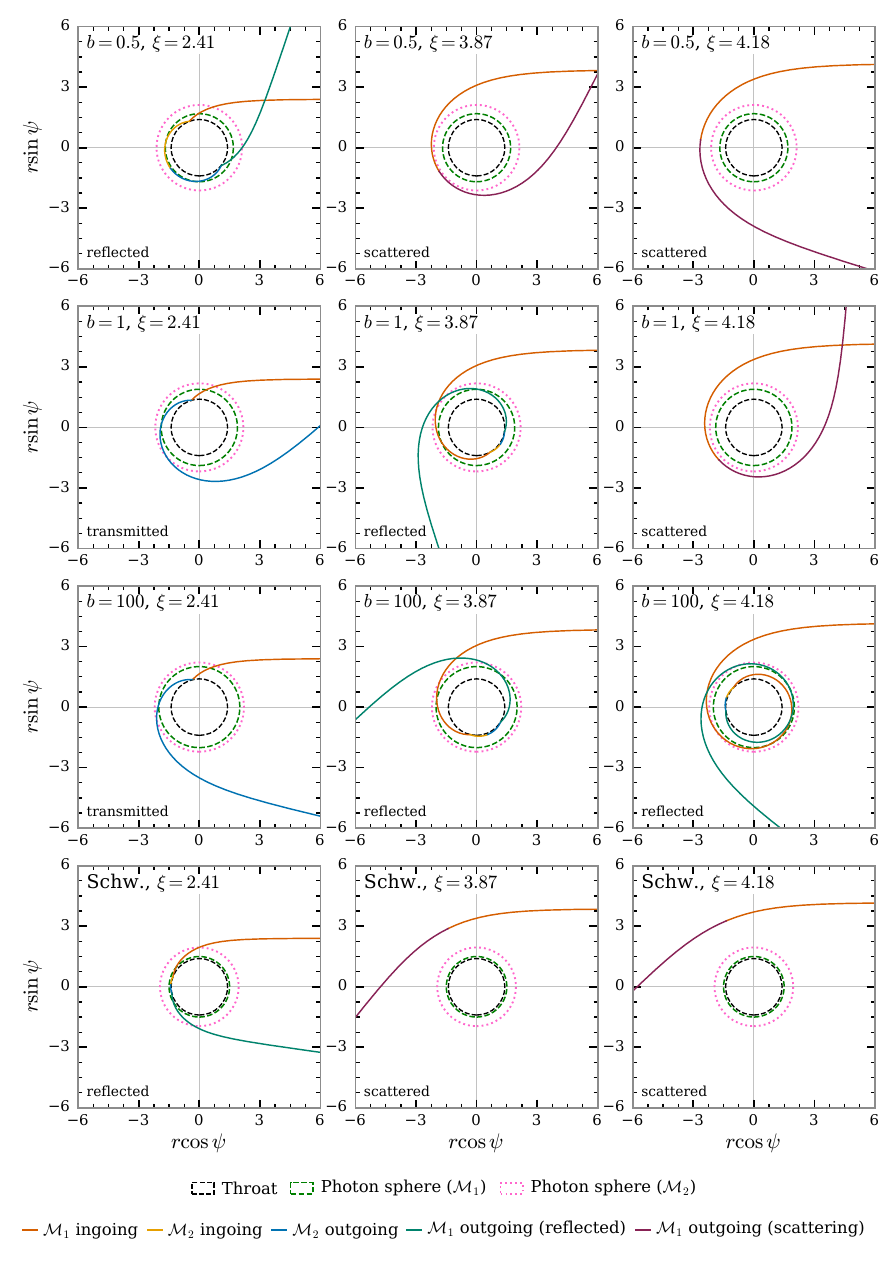}
\caption{Backward rays of the observer on side 1 with impact parameters $\xi=2.41$, $3.87$ and $4.18$ (columns) for $b=0.5$, $1$, $100$ and the Schwarzschild control (Schw.), with $r_{h1}=1$, $r_{h2}=1.3$ and $a=1.4$, in the polar coordinates $(r,\psi)$ of the orbital plane and in units of $\ell_{\rm EYM}$. Both sides share the diagram. Ingoing and outgoing denote the portions before and after the turning point; a transmitted ray is outgoing on $\mathcal{M}_{2}$. The lower left corner gives the class of the ray.}
\label{fig:trajectories}
\end{minipage}
\end{figure*}

Figure~\ref{fig:trajectories} shows representative rays of the three ray classes for $b=0.5$, $1$ and $100$ and for the Schwarzschild control. Each panel contains one backward ray of the observer on side 1, drawn in its orbital plane with the polar coordinates $(r,\psi)$, so that the ray arrives from the right at the height $\xi$ above the horizontal axis. The two sides share the diagram. A ray that crosses the throat continues on $\mathcal{M}_{2}$ with $r$ increasing again, so that its portions on $\mathcal{M}_{2}$ are also drawn outside the throat circle and are distinguished from those on $\mathcal{M}_{1}$ by their color. The corner that the curves show at the throat belongs to this representation and is not a refraction. By Eqs.~\eqref{eq:orbit} and~\eqref{eq:incidence}, the slope of the curve at the throat is $|dr/d\psi|=a\sqrt{N_{i}(a)}\cot\vartheta$ on side $i$, with the same $\vartheta$ on both sides. It is therefore multiplied by $\sqrt{N_{2}(a)/N_{1}(a)}$ when the ray enters $\mathcal{M}_{2}$, whatever the value of $\xi$, and this factor lies between $0.52$ and $0.54$ in the colored shells and equals $0.50$ in the control.

The impact parameters are the same in the four rows, so that each column follows one point of the image plane through the four geometries. The class of this point changes from row to row because the two critical impact parameters increase with $b$ (Table~\ref{tab:optical}), with $Z\,\xi_{c,2}=2.54$ and $\xi_{c,1}=4.05$ for $b=1$. The ray with $\xi=2.41$ lies inside the band~\eqref{eq:band} for $b=0.5$, $5\%$ above its lower edge, and is reflected, whereas for $b=1$ and $b=100$ it lies below the band and is transmitted. The ray with $\xi=3.87$ is scattered for $b=0.5$, for which $\xi_{c,1}=3.69$, and reflected for $b=1$ and $b=100$. The ray with $\xi=4.18$ is scattered for $b=0.5$ and $b=1$ and is reflected only for $b=100$, where it lies $0.5\%$ below $\xi_{c,1}=4.20$. In Fig.~\ref{fig:potential} the level $\xi^{-2}$ of a given ray is the same for all the curves, and the lowering of the profile with $b$ takes this level from below the maximum of $\mathcal{M}_{1}$ to the interval between the two maxima and then above both of them. As $b$ increases, the class of a point of the image plane therefore changes in the order scattered, reflected, transmitted, and each column of Fig.~\ref{fig:trajectories} shows one step of this sequence.

The control has the smallest critical impact parameters (Table~\ref{tab:optical}). The ray with $\xi=2.41$ lies in the upper part of its band, $7\%$ below $\xi_{c,1}$, and is reflected, while $\xi=3.87$ and $\xi=4.18$ exceed $\xi_{c,1}$ by $49\%$ and $61\%$. With the deflection angle defined as $\psi_{\rm tot}-\pi$, these two rays are deflected by $52^{\circ}$ and $45^{\circ}$, against $244^{\circ}$ and $163^{\circ}$ for $b=0.5$ at the same impact parameters. The comparison is made at equal horizon radii and at equal $\xi$ in units of $\ell_{\rm EYM}$. Since the control has the smaller masses (Sec.~\ref{sec:shell}), a given $\xi$ is a larger multiple of the mass in the control than in the colored shells.

Most of the reflected rays turn back close to the throat. The three reflected rays of the columns $\xi=3.87$ and $\xi=4.18$ have $r_{t}-a$ between $0.04$ and $0.07$, and the reflected ray of the control has $r_{t}-a=0.02$, so that their portions on $\mathcal{M}_{2}$ are short arcs next to the throat circle. For the three colored rays $\xi^{-2}$ exceeds the value of the matched potential at the throat by $29\%$ to $50\%$, and for the ray of the control by $18\%$. The inner slope of $\mathcal{M}_{2}$ covers this difference within a small fraction of the distance $r_{{\rm ph},2}-a$, because the throat lies only $0.1$ above the horizon radius of the seed of $\mathcal{M}_{2}$, where $A_{2}$ vanishes, and the potential rises steeply there. The reflected ray with $\xi=2.41$ for $b=0.5$ behaves differently, since it lies near the lower edge of the band. Its level is $2.5$ times the value at the throat, close to the factor $2.8$ reached at the maximum, and its turning point, at $r_{t}=1.75$, lies about halfway between the throat and the photon sphere of $\mathcal{M}_{2}$.

The number of turns depends on the class of the ray and on its distance to a critical impact parameter. The ray with $\xi=4.18$ for $b=100$, which is the closest to a critical value, has $n=2.90$, the largest orbit number of the figure. It circles next to the photon sphere of $\mathcal{M}_{1}$ before reaching the throat and again after leaving it, which is the case $p=2$ of Eq.~\eqref{eq:nedge}. Four other rays of the colored shells lie between $3\%$ and $8\%$ away from $\xi_{c,1}$. The two reflected ones, $\xi=3.87$ for $b=1$ and $b=100$, have $n=1.81$ and $1.62$, and the two scattered ones, $\xi=3.87$ for $b=0.5$ and $\xi=4.18$ for $b=1$, have $n=1.18$ and $1.24$, consistent with the larger coefficient of the logarithm on the reflected side.

With the three ranges of $n$ given after Eq.~\eqref{eq:faceon}, a point of the image plane changes its type from one geometry to another. At $\xi=4.18$ the ray is direct in the control, with $n=0.63$, belongs to the lensing ring for $b=0.5$ and $b=1$, with $n=0.95$ and $1.24$, and to the photon ring for $b=100$. At $\xi=3.87$ it is direct in the control, with $n=0.65$, in the lensing ring for $b=0.5$ and in the photon ring for $b=1$ and $b=100$. At $\xi=2.41$ the four rays have $n$ between $0.96$ and $1.20$, in the range of the lensing ring, although two of them are reflected and two are transmitted. For reflected and transmitted rays some of the crossings of the equatorial plane take place on $\mathcal{M}_{2}$, where there is no emitting matter, and $n$ alone does not tell which crossings lie on the disk.

\begin{figure}[tbp]
\centering
\begin{minipage}{\columnwidth}
\centering
\includegraphics[width=\linewidth]{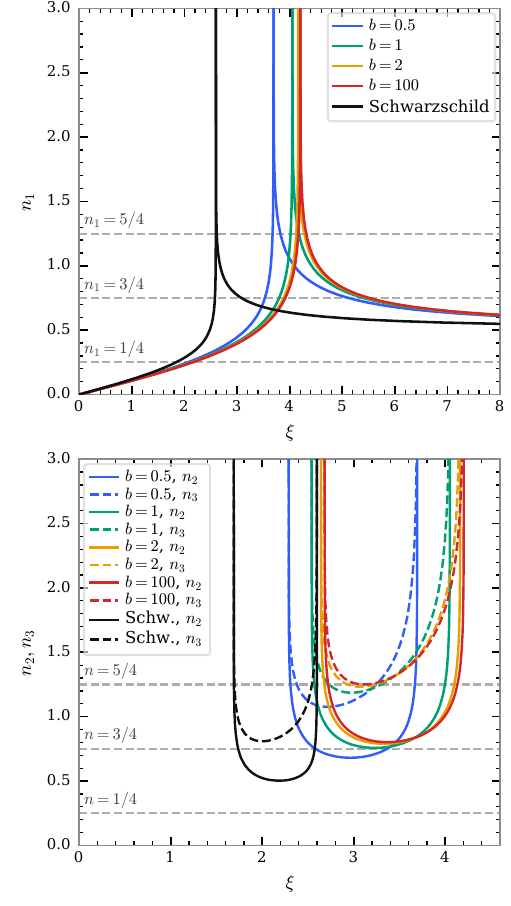}
\caption{Partial orbit numbers of the observer on side 1 as functions of the impact parameter $\xi$ for the thin-shell wormholes with $r_{h1}=1$, $r_{h2}=1.3$ and $a=1.4$, in units of $\ell_{\rm EYM}$. The colors distinguish $b=0.5$, $1$, $2$ and $100$ and the Schwarzschild control (Schw.\ in the lower panel). Upper panel: $n_{1}$ of Eq.~\eqref{eq:npartone}. Lower panel: $n_{2}$ (solid lines) and $n_{3}$ (dashed lines) of Eqs.~\eqref{eq:nparttwo} and~\eqref{eq:npartthree}, which exist in the band of reflected rays, $Z\,\xi_{c,2}<\xi<\xi_{c,1}$. The horizontal dashed lines mark the levels $1/4$, $3/4$ and $5/4$, at which the backward ray of the face-on observer meets the equatorial plane for the first, second and third time.}
\label{fig:orbitnumber}
\end{minipage}
\end{figure}

The side of a crossing is fixed by the azimuth that the ray has accumulated at each passage through the throat, whereas Eqs.~\eqref{eq:psiscat}--\eqref{eq:psirefl} give only the azimuth of the complete ray. Following Ref.~\cite{Peng2021Observational}, we introduce three partial orbit numbers for the observer on side 1, which are shown in Fig.~\ref{fig:orbitnumber}. The first one is
\begin{equation}
n_{1}(\xi)\equiv
\begin{cases}
\Theta_{1}(a,\infty;\xi)/2\pi, & \xi<\xi_{c,1},\\[2pt]
\Theta_{1}(r_{t},\infty;\xi)/\pi, & \xi>\xi_{c,1},
\end{cases}
\label{eq:npartone}
\end{equation}
which is the orbit number accumulated by the backward ray when it first reaches the throat and, for a scattered ray, the orbit number~\eqref{eq:orbitnumber} itself. The other two are defined in the band~\eqref{eq:band},
\begin{align}
n_{2}(\xi)&\equiv n_{1}(\xi)+\frac{\Theta_{2}(a,r_{t};\xi)}{\pi},\label{eq:nparttwo}\\
n_{3}(\xi)&\equiv 2\,n_{1}(\xi)+\frac{\Theta_{2}(a,r_{t};\xi)}{\pi},\label{eq:npartthree}
\end{align}
where $n_{2}$ is the value accumulated when the reflected ray is back at the throat and $n_{3}$ coincides with $n$ of Eqs.~\eqref{eq:psirefl} and~\eqref{eq:orbitnumber}. The subscripts of $n_{1}$, $n_{2}$ and $n_{3}$ number these stages of the ray and do not refer to the sides of the shell.

By Eq.~\eqref{eq:faceon}, the backward ray of the face-on observer meets the equatorial plane each time the accumulated orbit number reaches $(2j-1)/4$. For a ray that reaches the throat, the $j$-th crossing lies on $\mathcal{M}_{1}$ before the throat if $(2j-1)/4<n_{1}$. The remaining crossings of a transmitted ray lie on $\mathcal{M}_{2}$ and collect no light. For a reflected ray the $j$-th crossing lies on $\mathcal{M}_{2}$ if $n_{1}<(2j-1)/4<n_{2}$, and on the disk again, after the second passage through the throat, if $n_{2}<(2j-1)/4<n_{3}$. The levels $1/4$, $3/4$ and $5/4$ of the first three crossings are drawn in Fig.~\ref{fig:orbitnumber} over the curves of the five cases.

In the upper panel the two branches of $n_{1}$ diverge at $\xi_{c,1}$ with the same coefficient, $\gamma_{1}/2\pi$, of Eq.~\eqref{eq:nedge}. The branch on the right is the orbit number of the scattered rays, which the shell shares with the black hole of the same exterior. It decreases toward the value $1/2$ of an undeflected ray, and at $\xi=8$ it equals $0.61$ to $0.62$ in the colored shells and $0.55$ in the control. The branch on the left starts at the radial ray, and Eq.~\eqref{eq:theta} gives $n_{1}\simeq(\xi/2\pi)\int_{a}^{\infty}S_{1}\,r^{-2}dr$ at small $\xi$. The slope is $1/(2\pi a)=0.114$ in the control, where $S_{1}=1$, and it is $5\%$ to $7\%$ smaller in the colored shells, because $S_{1}<1$ near the throat. The five curves therefore stay close to one another for $\xi\lesssim 2$, with the control above the others. The left branch reaches $1/4$ at $\xi=2.06$ to $2.15$ in the colored shells and at $\xi=1.84$ in the control. This impact parameter is the apparent radius of the throat, $\xi_{a}$ of Sec.~\ref{sec:transfer}.

With the ranges of Ref.~\cite{Gralla2019Black}, the scattered rays belong to the photon ring, $n_{1}>5/4$, up to a distance of $2.7\%$ to $3.5\%$ of $\xi_{c,1}$ above this value in the colored shells, and to the lensing ring, $n_{1}>3/4$, up to $31\%$ to $39\%$ above it. In the control the two distances are $0.6\%$ and $19\%$. They correspond to $\xi=5.23M$ and $6.17M$ with $M=r_{h1}/2$, the Schwarzschild values of Ref.~\cite{Gralla2019Black}. On the left branch, $n_{1}>3/4$ in the last $4.4\%$ to $6.8\%$ below $\xi_{c,1}$ in the colored shells and in the last $0.7\%$ in the control. These distances are fractions of $\xi_{c,1}$ and do not depend on the unit of length. Their growth from the control to the colored shells is in line with Eq.~\eqref{eq:nedge}, according to which a given orbit number is reached at a relative distance to $\xi_{c,1}$ that scales as $\exp(-2\pi n/\gamma_{1})$, with $\gamma_{1}$ between $1.481$ and $1.589$ instead of $1$. Among the colored shells the distances above $\xi_{c,1}$ decrease as $b$ increases, although $\gamma_{1}$ is smallest for $b=0.5$, so that the constant of Eq.~\eqref{eq:nedge} also depends on $b$. The distances below $\xi_{c,1}$ increase with $b$, consistent with the growth of the separation $r_{{\rm ph},1}-a$ between the photon sphere and the throat, since the left branch collects azimuth only down to the throat.

In the lower panel $n_{2}$ and $n_{3}$ diverge at the two edges of the band. At the lower edge the turning point approaches the photon sphere of $\mathcal{M}_{2}$, the divergence comes from $\Theta_{2}$, and the two curves of each case rise together, separated by $n_{3}-n_{2}=n_{1}$, which is finite there and equals $0.29$ to $0.33$ in the colored shells and $0.22$ in the control. At the upper edge the divergence comes from $\Theta_{1}(a,\infty;\xi)$, which enters $n_{2}$ once and $n_{3}$ twice, the latter being the case $p=2$ of Eq.~\eqref{eq:nedge}, and the dashed curves leave the frame before the solid ones. Between the edges, $n_{2}-n_{1}=\Theta_{2}(a,r_{t};\xi)/\pi$ is the orbit number swept on $\mathcal{M}_{2}$. It decreases monotonically across the band, because the turning point moves toward the throat as $\xi$ increases, and at the upper edge it is reduced to $0.07$ for $b=0.5$, to $0.14$ for $b=100$ and to $0.03$ in the control, in line with the short arcs on $\mathcal{M}_{2}$ of Fig.~\ref{fig:trajectories}. Since $n_{1}$ increases with $\xi$, the sums $n_{2}$ and $n_{3}$ have one minimum each, and that of $n_{2}$ lies at the larger $\xi$. In the colored shells the minimum of $n_{3}$ is found at $28\%$ to $30\%$ of the width of the band above its lower edge and that of $n_{2}$ at $45\%$ to $48\%$. The minima of $n_{2}$ are $0.680$, $0.757$, $0.789$ and $0.802$ for $b=0.5$, $1$, $2$ and $100$, and $0.502$ in the control. The minimum of $n_{3}$ is the smallest orbit number of a reflected ray, $n_{\min}$. It lies between $1.076$ and $1.250$ in the colored shells and equals $0.809$ in the control, whose reflected rays wind less.

The position of the curves with respect to the three levels tells which crossings lie on the disk. In the colored shells $n_{1}>1/4$ in the whole band, so that the first crossing of every reflected ray lies on the disk. In the control $n_{1}<1/4$ in the lowest $17\%$ of the band, where the first crossing lies on $\mathcal{M}_{2}$. The second crossing depends on $b$. For $b=1$, $2$ and $100$ the solid curves stay above $3/4$, by less than $0.01$ for $b=1$, while $n_{1}<3/4$ except in the upper $17\%$ to $19\%$ of the band. In the remaining $81\%$ to $83\%$ the second crossing lies on $\mathcal{M}_{2}$, and the ray meets the disk at its first crossing and not again before the third one. For $b=0.5$ the solid curve drops below $3/4$ for $2.58<\xi<3.36$, which is $56\%$ of the band. There the level $3/4$ lies between $n_{2}$ and $n_{3}$ and no level lies between $n_{1}$ and $n_{2}$, so that the ray returns to $\mathcal{M}_{1}$ without meeting the equatorial plane on $\mathcal{M}_{2}$ and its second crossing lies on the disk. The same holds in $81\%$ of the band of the control. A third crossing requires $n_{3}>5/4$. The part of the band with $n_{3}<5/4$ is $62\%$ of its width for $b=0.5$, $38\%$ for $b=1$ and $20\%$ for $b=2$, and it is marginal for $b=100$, for which $n_{\min}=1.2499$ is within $2\times 10^{-4}$ of $5/4$. Where $n_{2}<5/4<n_{3}$ the third crossing lies on the disk after the return, and $n_{2}$ exceeds $5/4$ only within $3\%$ to $7\%$ of the band next to its edges in the colored shells and within $0.3\%$ in the control. Between $b=0.5$ and $b=1$ the reflected band thus changes from rays that mostly meet the disk a second time after the return, as in the control, to rays whose second crossing falls on the far side and collects no light.

The reflected rays of Fig.~\ref{fig:trajectories} illustrate the two cases for the face-on observer. The ray with $\xi=2.41$ for $b=0.5$ has $n_{1}=0.31$, $n_{2}=0.89$ and $n_{3}=1.20$. It crosses the disk on the way in, meets the equatorial plane a second time on $\mathcal{M}_{2}$, where it sweeps $0.58$ of an orbit, and leaves without a third crossing, so that it collects light only once. The ray with $\xi=3.87$ for $b=100$, with $n_{1}=0.71$ and $n_{2}=0.91$, also has its second crossing on $\mathcal{M}_{2}$, followed by a third one on the disk after the return. For the other three reflected rays no level lies between $n_{1}$ and $n_{2}$, which are $0.83$ and $0.98$ for $\xi=3.87$ and $b=1$, $1.38$ and $1.52$ for $\xi=4.18$ and $b=100$, and $0.44$ and $0.54$ in the control. Their short arcs on $\mathcal{M}_{2}$ do not reach the equatorial plane, and their four, six and two crossings all lie on the disk. The radii of the crossings follow from the transfer functions of Sec.~\ref{sec:transfer}.

\section{Transfer functions of the disk}\label{sec:transfer}

For the face-on observer of Sec.~\ref{sec:rays}, the $j$-th transfer function $r_{j}(\xi)$ is the areal radius of the $j$-th crossing of the equatorial plane, at which the accumulated azimuth reaches $\psi_{j}$ of Eq.~\eqref{eq:faceon}. It must be supplemented by the side $i_{j}(\xi)$ on which the crossing occurs, since only the crossings with $i_{j}=o$ lie on the disk, and by the sign $\epsilon_{j}(\xi)$ of the radial velocity of the backward ray at the crossing, which is needed for gas with radial motion. A crossing on the far side keeps its place in the count, so that the index $j$ of a crossing on the disk is always fixed by the accumulated azimuth. Along the backward ray the azimuth is, on the successive branches,
\begin{align}
\psi&=\Theta_{o}(r,\infty;\xi),\label{eq:branchin}\\
\psi&=2\,\Theta_{o}(r_{t},\infty;\xi)-\Theta_{o}(r,\infty;\xi),\label{eq:branchscat}\\
\psi&=\Theta_{o}(a,\infty;\xi)+\Theta_{f}(a,r;\xi),\label{eq:branchfar}\\
\psi&=\Theta_{o}(a,\infty;\xi)+2\,\Theta_{f}(a,r_{t};\xi)-\Theta_{f}(a,r;\xi),\label{eq:branchback}\\
\psi&=2\,\Theta_{o}(a,\infty;\xi)+2\,\Theta_{f}(a,r_{t};\xi)-\Theta_{o}(r,\infty;\xi).\label{eq:branchout}
\end{align}
Equation~\eqref{eq:branchin} holds on the observer's side before any turning point ($i=o$, $\epsilon=-1$) and Eq.~\eqref{eq:branchscat} after the turning point of a scattered ray ($i=o$, $\epsilon=+1$). Equation~\eqref{eq:branchfar} holds on the far side while the ray moves away from the throat ($i=f$, $\epsilon=+1$), Eq.~\eqref{eq:branchback} after the turning point of a reflected ray ($i=f$, $\epsilon=-1$), and Eq.~\eqref{eq:branchout} on the observer's side after the second crossing of the throat ($i=o$, $\epsilon=+1$). The transfer function $r_{j}(\xi)$ solves $\psi=\psi_{j}$ on the branch where this value is attained, the crossing being a point of the disk on the branches~\eqref{eq:branchin}, \eqref{eq:branchscat} and~\eqref{eq:branchout}, and Eqs.~\eqref{eq:psiscat}--\eqref{eq:psirefl} are the limits $r\to\infty$ of the last branch of each class. For a ray of the observer on side 1 that reaches the throat, $2\pi n_{1}$ of Eq.~\eqref{eq:npartone} is the value of $\psi$ at the end of the branch~\eqref{eq:branchin}, and for a reflected ray $2\pi n_{2}$ and $2\pi n_{3}$ of Eqs.~\eqref{eq:nparttwo} and~\eqref{eq:npartthree} are the values at the end of the branches~\eqref{eq:branchback} and~\eqref{eq:branchout}, which is the content of the crossing rule of Sec.~\ref{sec:rays}.

One impact parameter organizes the central part of the face-on image. The function $\Theta_{o}(a,\infty;\xi)$ vanishes for a radial ray and grows monotonically with $\xi$, diverging at $\xi_{c,o}$. It equals $\pi/2$ at a value $\xi_{a}$,
\begin{equation}
\Theta_{o}(a,\infty;\xi_{a})=\frac{\pi}{2},
\label{eq:xia}
\end{equation}
which is the apparent radius of the throat in the direct image and, for the observer on side 1, the impact parameter at which $n_{1}=1/4$ in Fig.~\ref{fig:orbitnumber}. For $\xi>\xi_{a}$ the first crossing lies on the disk, at $r_{1}>a$, with $r_{1}\to a$ as $\xi\to\xi_{a}$, and for $\xi<\xi_{a}$ the ray reaches the throat before meeting the equatorial plane. A transmitted ray with $\xi<\xi_{a}$ therefore never meets the disk, since it does not return from the far side, and it collects no light. In the colored shells and for both observers $\xi_{a}$ lies between $2.06$ and $2.15$, below the smallest critical impact parameter, so that the inner edge of the direct image belongs to the region of transmitted rays and the center $\xi<\xi_{a}$ of the image is dark. This darkness comes from the truncation of the disk at the throat and from the absence of emitting matter on the far side. The rays of this region are not captured, since they escape to the infinity of the far side. The inner edge of the illuminated region is thus set by the crossings of the disk that the rays admit, as found for symmetric shells in nonlinear electrodynamics~\cite{Reboucas2026Fractional}. The Schwarzschild control is an exception: for the observer on side 1, $\xi_{a}=1.84$ exceeds $\zeta\,\xi_{c,1}=1.69$, and the inner edge of the direct image falls inside the reflected band. A reflected ray with $\xi<\xi_{a}$ passes the throat without meeting the disk, but it comes back and can meet the disk on the way out.

\begin{figure*}[tbp]
\begin{minipage}{\textwidth}
\centering
\includegraphics[width=\linewidth]{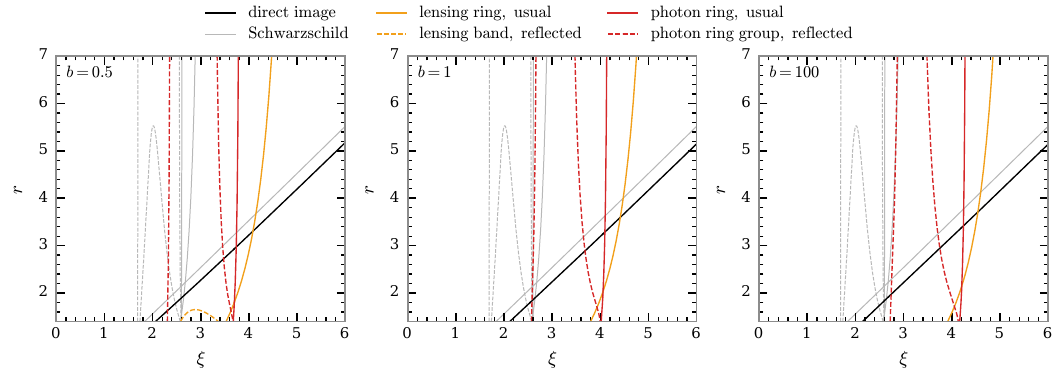}
\caption{Transfer functions $r_{j}(\xi)$ of the disk, which lies on the observer's side only, for the face-on observer on side 1 and for $b=0.5$, $1$ and $100$ (columns), with $r_{h1}=1$, $r_{h2}=1.3$ and $a=1.4$, in units of $\ell_{\rm EYM}$. Black, orange and red curves are $r_{1}$ (direct image), $r_{2}$ and $r_{3}$. Solid lines (usual) are crossings of the disk that precede any passage of the ray through the throat. Dashed lines (reflected) are crossings on the way out of a reflected ray, which form the lensing band for $j=2$ and the photon ring group for $j=3$. Crossings of the equatorial plane on $\mathcal{M}_{2}$, where there is no emitting matter, are not shown. The gray curves, the same in the three panels, are those of the Schwarzschild control, with the same line styles. The frame starts at the throat, $r=a$.}
\label{fig:transfer}
\end{minipage}
\end{figure*}

Figure~\ref{fig:transfer} shows the first three transfer functions of the disk for the observer on side 1. The curve $r_{1}$ of the direct image leaves the throat at $\xi_{a}=2.06$, $2.12$ and $2.15$ for $b=0.5$, $1$ and $100$ and is close to a straight line of unit slope: between $\xi=3$ and $\xi=6$ it rises by $2.91$ to $2.92$ in the colored shells and by $2.98$ in the control. The direct image is thus an almost undistorted map of the disk, shifted in $\xi$. At $\xi=4$ the shift $\xi-r_{1}$ is $0.78$ to $0.82$ in the colored shells and $0.47$ in the control, of the order of the mass of the exterior of side 1, which is $0.905$ to $0.937$ in the former and $1/2$ in the latter (Sec.~\ref{sec:background}). A given ring of the disk therefore appears at a larger $\xi$ in the colored images. The curve $r_{1}$ is continuous across the two critical impact parameters, since the first crossing takes place before the ray reaches its turning point or the throat. No curve enters the region $\xi<\xi_{a}$ of the colored panels, which is the dark center of the image, whereas the gray curves of the control begin at smaller $\xi$, the first of them next to the lower edge of its band, at $\xi=1.69$.

The solid orange and red curves are the lensing ring and the photon ring of the rays that have not passed through the throat. For $\xi>\xi_{c,1}$ they belong to the scattered rays and coincide with those of the black hole with the same exterior. Below $\xi_{c,1}$ they continue down to the throat, which they reach where $n_{1}=3/4$ and $n_{1}=5/4$ (Fig.~\ref{fig:orbitnumber}), that is, $4.4\%$ to $6.8\%$ and $0.5\%$ to $0.9\%$ of $\xi_{c,1}$ below this value in the colored shells. Both curves are much steeper than $r_{1}$, which expresses the demagnification of the higher-order images. Within the frame, the part $a\leq r\leq 7$ of the disk occupies $\Delta\xi=0.94$ to $0.95$ in the lensing ring of the colored shells and $0.31$ in that of the control, and about $0.11$ against $0.01$ in the photon ring. The higher-order images are therefore about three and ten times wider in the colored shells. Part of this difference comes from the larger scale of the colored exteriors at equal horizon radius, and in units of $\xi_{c,1}$ the factors are about two and six. The remaining difference is in line with Eq.~\eqref{eq:nedge}, according to which a larger $\gamma_{1}$ places a given orbit number farther from $\xi_{c,1}$.

The dashed curves exist only inside the band~\eqref{eq:band} and give the crossings of the disk on the way out of the reflected rays, which have no counterpart in a black hole. By the crossing rule of Sec.~\ref{sec:rays}, the dashed branch of order $j$ occupies the part of the band where $n_{2}<(2j-1)/4<n_{3}$. It reaches the throat where $n_{2}=(2j-1)/4$, and it recedes to infinity where $n_{3}=(2j-1)/4$, because there the outgoing ray completes the azimuth $\psi_{j}$ only asymptotically. For $j=2$ the condition $n_{3}>3/4$ holds in the whole band in all the cases, and the branch is an arch with both ends at the throat, the lensing band of Ref.~\cite{Peng2021Observational}. In the control it extends over $1.74<\xi<2.57$ and reaches $r=5.53$. This interval is $92\%$ of the band. It consists of the $81\%$ quoted in Sec.~\ref{sec:rays}, where the arch is a second image of the disk, and of a further $11\%$ with $\xi<\xi_{a}$, where the first crossing lies on $\mathcal{M}_{2}$ and the arch is the first image. For $b=0.5$ it extends over $2.58<\xi<3.36$ but reaches only $r=1.65$, so that it shows twice the narrow ring $a\leq r\leq 1.65$ next to the throat. For $b=1$ and $b=100$ there is no arch, since $n_{2}>3/4$ in the whole band (Sec.~\ref{sec:rays}). Where the arch exists, its height follows the minimum of $n_{2}$, which is $0.502$ in the control and $0.680$ for $b=0.5$.

For $j=3$ the condition $n_{3}>5/4$ fails in the middle of the band, and the dashed red curve, the photon ring group of Ref.~\cite{Guo2023Optical}, splits into two pieces. The first one leaves the throat $1\%$ to $3\%$ of the width of the band above its lower edge and rises to infinity. The second one comes down from infinity and reaches the throat $2\%$ to $5\%$ of the width of the band below $\xi_{c,1}$. Between them no third crossing exists, in the fractions of the band given in Sec.~\ref{sec:rays}, $62\%$ for $b=0.5$ and $38\%$ for $b=1$. For $b=100$, for which $n_{\min}$ is within $2\times 10^{-4}$ of $5/4$, the two pieces leave the frame at $\xi=2.87$ and $\xi=3.48$, and between these values the third crossing, where it exists, lies beyond $r=7$. Within the frame the two pieces together occupy $\Delta\xi=0.37$, $0.62$ and $0.80$ for $b=0.5$, $1$ and $100$, against $0.05$ in the control. They are $3.5$ to $7.3$ times wider than the photon ring of the same panel, and their width grows from $b=0.5$ to $b=1$ and to $b=100$, whereas the lensing band is present only for $b=0.5$.

For a disk on the observer's side only, and at equal horizon radii and throat radius, the hair thus changes the content of the reflected band. In the hairless shell the lensing band covers most of the reflected band, and the reflected rays of the asymmetric shells of Refs.~\cite{Peng2021Observational,Luo2024Observational} also form a lensing band, together with additional photon rings. For $b=1$ and $b=100$ the reflected band contains no lensing band: below its upper $17\%$ to $19\%$, where the solid curve $r_{2}$ has entered it, a reflected ray does not return to the disk before its third crossing. For $b=1$ the direct image is then the only contribution between the two pieces of the photon ring group. The transfer functions give the position of each contribution and, through the slope $dr_{j}/d\xi$, its demagnification. Its brightness depends in addition on the frequency ratio and on the emission profile of Sec.~\ref{sec:gas}, which can remove a contribution altogether. The arch of $b=0.5$, for instance, lies inside the photon sphere of side 1 and is seen only if the disk emits down to the throat.

\section{Moving emitting gas and observed intensity}\label{sec:gas}

The gas of the disk is modeled as a set of test particles on timelike geodesics of the equatorial plane of the observer's side. In this section and in Sec.~\ref{sec:appearance} the index $i$ denotes the side of the disk, $i=o$. The four-velocity is $u^{\mu}=(u^{t},u^{r},0,u^{\phi})$, normalized by $-A_{i}(u^{t})^{2}+(u^{r})^{2}/N_{i}+r^{2}(u^{\phi})^{2}=-1$. On a circular orbit the radial geodesic equation gives the angular velocity $\Omega_{i}\equiv u^{\phi}/u^{t}$ and, with the normalization, the four-velocity
\begin{equation}
\Omega_{i}=\sqrt{\frac{A_{i}'}{2r}},\qquad u^{\mu}_{\rm circ}=\frac{(1,0,0,\Omega_{i})}{\sqrt{q_{i}}},
\label{eq:ucirc}
\end{equation}
where
\begin{equation}
q_{i}(r)\equiv A_{i}(r)-\frac{r\,A_{i}'(r)}{2}.
\label{eq:qfun}
\end{equation}
Circular geodesics exist where $q_{i}>0$, that is, outside the photon sphere, by Eq.~\eqref{eq:photonsphere}. Their specific energy and specific angular momentum are
\begin{equation}
\mathcal{E}_{i}=\frac{A_{i}}{\sqrt{q_{i}}},\qquad \ell_{i}=\frac{r^{2}\,\Omega_{i}}{\sqrt{q_{i}}}.
\label{eq:elcirc}
\end{equation}
These relations involve $A_{i}$ only; the function $S_{i}$ does not enter the circular motion separately. The orbits are stable where $\ell_{i}$ increases outward, and the ISCO is the root $r_{{\rm I},i}$ of
\begin{equation}
r\,A_{i}A_{i}''+3A_{i}A_{i}'-2r\,A_{i}'^{2}=0
\label{eq:isco}
\end{equation}
outside the photon sphere. Each of the eight exteriors has a single such root, with stable orbits outside it, and we denote by $\mathcal{E}_{{\rm I},i}$ and $\ell_{{\rm I},i}$ the values of Eq.~\eqref{eq:elcirc} there. The ISCO moves outward as $b$ increases, from $r_{{\rm I}}=3.48$ to $4.54$ for $r_{h}=1$ and from $4.21$ to $4.56$ for $r_{h}=1.3$, with $\mathcal{E}_{{\rm I}}$ between $0.919$ and $0.933$; the Schwarzschild values are $r_{{\rm I}}=3r_{h}$ and $\mathcal{E}_{{\rm I}}=2\sqrt{2}/3$.

Inside the ISCO the gas falls toward the throat conserving $\mathcal{E}_{{\rm I},i}$ and $\ell_{{\rm I},i}$,
\begin{equation}
u^{\mu}_{\rm pl}=\left(\frac{\mathcal{E}_{{\rm I},i}}{A_{i}},\,-\frac{\sqrt{\mathcal{F}_{i}}}{S_{i}},\,0,\,\frac{\ell_{{\rm I},i}}{r^{2}}\right),
\label{eq:uplunge}
\end{equation}
with
\begin{equation}
\mathcal{F}_{i}(r)\equiv\mathcal{E}_{{\rm I},i}^{2}-A_{i}(r)\left(1+\frac{\ell_{{\rm I},i}^{2}}{r^{2}}\right).
\label{eq:ffun}
\end{equation}
The factor $1/S_{i}$ in the radial component comes from $g_{tt}g_{rr}=-S_{i}^{2}$ and is absent in the metrics with $g_{tt}g_{rr}=-1$. The function $\mathcal{F}_{i}$ and its first two derivatives vanish at the ISCO, so the velocity field is continuous there, and $\mathcal{F}_{i}>0$ for $a\leq r<r_{{\rm I},i}$ in all the configurations. The disk thus follows Eq.~\eqref{eq:ucirc} for $r\geq r_{{\rm I},i}$ and Eq.~\eqref{eq:uplunge} for $a\leq r<r_{{\rm I},i}$. Since $r_{{\rm I},i}>r_{{\rm ph},i}>a$ on every exterior, both regimes are present whichever side holds the disk. The gas rotates in the sense of increasing $\phi$, $u^{\phi}>0$. This pressureless flow is a kinematic prescription of the type used for thin disks~\cite{Page1974Disk,Cunningham1975Effects}, whose inner part follows the geodesic inspiral from the ISCO~\cite{Mummery2022Inspirals}, and it has been used for black holes with Yang--Mills fields~\cite{Chen2026Geodesic} and for thin-shell wormholes~\cite{Zhong2026Regularization,Reboucas2026Fractional}. It is not a hydrodynamic solution, and the gas is not followed after it reaches the shell.

The photon received by the observer has, on the observer's side, the covariant momentum components $k_{t}=-1$, since $\mathcal{Z}_{o}=1$, and
\begin{equation}
k_{r}=\frac{s\,\sqrt{\mathcal{R}_{i}(r;\xi)}}{N_{i}(r)\,S_{i}(r)},
\label{eq:kr}
\end{equation}
where $s=\pm 1$ is the sign of the radial velocity of the photon on its way to the observer, opposite to that of the backward ray, $s=-\epsilon_{j}$ at the $j$-th crossing. Its angular momentum about the axis of the disk, per unit energy at the observer, is denoted by $k_{\phi}$; it vanishes for the face-on observer and is given in Sec.~\ref{sec:inclined} for an inclined one. The ratio between the observed and the emitted frequencies is $g\equiv\nu_{\rm obs}/\nu_{\rm em}=(k_{\mu}u^{\mu}_{\rm obs})/(k_{\mu}u^{\mu})$, with $u^{\mu}_{\rm obs}$ the four-velocity of the observer. For a static observer at the infinity of side $o$, for whom $-k_{\mu}u^{\mu}_{\rm obs}=1$,
\begin{equation}
g=\frac{1}{u^{t}-k_{r}\,u^{r}-k_{\phi}\,u^{\phi}}.
\label{eq:gdef}
\end{equation}
For the two branches of the flow this gives
\begin{align}
g_{\rm circ}&=\frac{\sqrt{q_{i}}}{1-\Omega_{i}\,k_{\phi}},\label{eq:gcirc}\\
g_{\rm pl}&=\frac{A_{i}}{\mathcal{E}_{{\rm I},i}+s\sqrt{\mathcal{R}_{i}\,\mathcal{F}_{i}}-A_{i}\,\ell_{{\rm I},i}\,k_{\phi}/r^{2}},\label{eq:gplunge}
\end{align}
all functions being evaluated at the emission radius. Since the disk and the observer lie on the same side, the shell factor $Z$ does not enter $g$: gas at a given radius is seen with the same frequency ratio as in the black hole with the same exterior, for a photon with the same $\xi$, $k_{\phi}$ and $s$. The shell acts on the image only through the paths of the rays. A disk on the far side, seen through the throat~\cite{Paul2020Observational,Macedo2026Multiphoton}, would instead carry the factor $\mathcal{Z}_{f}$ of the photon energy at emission. The term with $s$ in Eq.~\eqref{eq:gplunge} is the radial Doppler shift of the infalling gas, which lowers $g$ for photons emitted outward ($s=+1$) and raises it for photons emitted inward ($s=-1$); it is present even for the face-on observer.

\begin{figure}[tbp]
\centering
\begin{minipage}{\columnwidth}
\centering
\includegraphics[width=\linewidth]{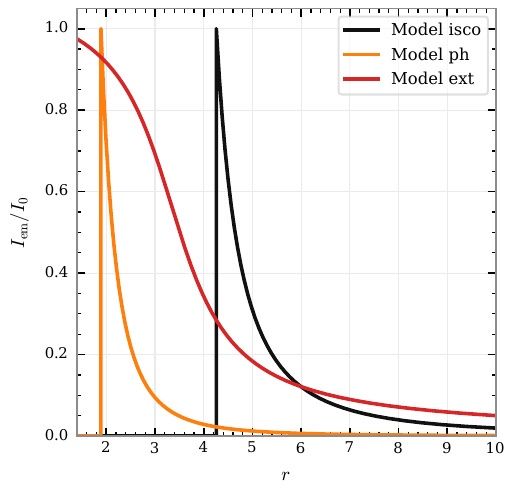}
\caption{Emitted intensity $I_{\rm em}/I_{0}$ of the three profiles of Eqs.~\eqref{eq:jisco}--\eqref{eq:jext} as a function of the areal radius $r$, in units of $\ell_{\rm EYM}$, for the disk on side 1 of the thin-shell wormhole with $b=1$, $r_{h1}=1$ and $a=1.4$. The curves labeled Model isco, Model ph and Model ext are $\mathcal{J}^{\rm isco}_{1}$, $\mathcal{J}^{\rm ph}_{1}$ and $\mathcal{J}^{\rm ext}_{1}$, respectively. The frame starts at the throat, $r=a$, and the vertical segments are the inner edges of the first two profiles, at the ISCO and at the photon sphere.}
\label{fig:emission}
\end{minipage}
\end{figure}

The disk emits isotropically in the rest frame of the gas, with an emitted intensity $I_{\rm em}(r)=I_{0}\,\mathcal{J}_{i}(r)$, where $I_{0}$ is a constant and $\mathcal{J}_{i}$ is a dimensionless radial profile. We adopt three phenomenological profiles, patterned on the three thin-disk models of Ref.~\cite{Gralla2019Black}, which differ in the position of the inner edge and in the steepness of the decay,
\begin{align}
\mathcal{J}^{\rm isco}_{i}(r)&=\left[\frac{M_{i}}{r-r_{{\rm I},i}+M_{i}}\right]^{2}\quad\text{for } r>r_{{\rm I},i},\label{eq:jisco}\\
\mathcal{J}^{\rm ph}_{i}(r)&=\left[\frac{M_{i}}{r-r_{{\rm ph},i}+M_{i}}\right]^{3}\quad\text{for } r>r_{{\rm ph},i},\label{eq:jph}\\
\mathcal{J}^{\rm ext}_{i}(r)&=\frac{\pi/2-\arctan\left[(r-r_{{\rm I},i}+M_{i})/M_{i}\right]}{\pi/2-\arctan\left[(r_{hi}-r_{{\rm I},i}+M_{i})/M_{i}\right]}\nonumber\\
&\hphantom{{}={}}\text{for } r\geq a,\label{eq:jext}
\end{align}
with $\mathcal{J}^{\rm isco}_{i}$ and $\mathcal{J}^{\rm ph}_{i}$ equal to zero inside the quoted radii. The first profile is confined to the region of circular motion, the second starts at the photon sphere and includes plunging gas, and the third extends to the throat. The normalization of $\mathcal{J}^{\rm ext}_{i}$ keeps the horizon radius of the seed black hole, so that the wormhole and the black hole with the same exterior have the same emissivity at equal radii. Figure~\ref{fig:emission} shows the three profiles for the disk on side 1 with $b=1$.

For the specific intensity $I_{\nu}$ at frequency $\nu$, the ratio $I_{\nu}/\nu^{3}$ is conserved along a ray. For emission integrated over frequency, and neglecting absorption, each crossing of the disk contributes the emitted intensity multiplied by $g^{4}$, and the intensity observed at the point of the image plane with polar coordinates $(\xi,\chi)$ is
\begin{equation}
I_{\rm obs}(\xi,\chi)=\sum_{j:\,i_{j}=o}g_{j}^{4}\,I_{\rm em}(r_{j}),
\label{eq:iobs}
\end{equation}
where the sum runs over the crossings of the ray that lie on the disk and $g_{j}$ is Eq.~\eqref{eq:gcirc} or Eq.~\eqref{eq:gplunge} at the $j$-th crossing~\cite{Luminet1979Image,Gralla2019Black}. The specific intensity at a fixed observed frequency carries $g^{3}$ in place of $g^{4}$.

In the case of Fig.~\ref{fig:emission}, $b=1$, the exterior of side 1 has $M_{1}=0.928$, $r_{{\rm ph},1}=1.890$ and $r_{{\rm I},1}=4.259$, so that the three profiles start at well-separated radii: the ISCO, the photon sphere and the throat. The profiles $\mathcal{J}^{\rm isco}_{1}$ and $\mathcal{J}^{\rm ph}_{1}$ jump from zero to unity at their inner edges and decay over the length $M_{1}$. The first one falls to $1/4$ at $r_{{\rm I},1}+M_{1}=5.19$ and to $0.019$ at $r=10$. The second one is steeper: it falls to $1/8$ at $r_{{\rm ph},1}+M_{1}=2.82$ and to $0.022$ at the ISCO. With $\mathcal{J}^{\rm ph}_{1}$ the emitted intensity on the circular orbits of Eq.~\eqref{eq:ucirc} therefore does not exceed this value, and the largest emitted intensities belong to the plunging gas of Eq.~\eqref{eq:uplunge}, between the photon sphere and the ISCO.

The profile $\mathcal{J}^{\rm ext}_{1}$ has no edge in the retained region. It equals $0.975$ at the throat and not unity, because Eq.~\eqref{eq:jext} is normalized at the horizon radius of the seed black hole, which lies in the removed region $r<a$. It decreases slowly at first, to $0.930$ at the photon sphere, passes through one half at $r=3.51$ and equals $0.284$ at the ISCO. At large radii it decays as $r^{-1}$, against $r^{-2}$ and $r^{-3}$ for the other two profiles. The curves of $\mathcal{J}^{\rm ext}_{1}$ and $\mathcal{J}^{\rm isco}_{1}$ therefore cross, at $r=5.99$, and beyond this radius the extended profile is the largest of the three: at $r=10$ it equals $0.050$, which is $2.6$ times the value of $\mathcal{J}^{\rm isco}_{1}$. For the other values of $b$ the three laws keep their form and are displaced with the scales of the exterior: the inner edges of $\mathcal{J}^{\rm isco}_{1}$ and $\mathcal{J}^{\rm ph}_{1}$ follow the ISCO and the photon sphere, which move outward by $1.06$ and $0.32$ between $b=0.5$ and $b=100$, while $M_{1}$ changes by less than $4\%$.

The inner edges of the profiles enter the image through the transfer functions of Fig.~\ref{fig:transfer}. For $b=1$ the curve $r_{1}$ of the direct image reaches the photon sphere at $\xi=2.64$ and the ISCO at $\xi=5.09$. With $\mathcal{J}^{\rm ext}_{1}$ the direct image starts at $\xi_{a}=2.12$, below the band~\eqref{eq:band}. With $\mathcal{J}^{\rm ph}_{1}$ it starts inside the band, $7\%$ of its width above the lower edge, and with $\mathcal{J}^{\rm isco}_{1}$ it starts at $1.26\,\xi_{c,1}$, outside the band. In the last case the solid curves $r_{1}$, $r_{2}$ and $r_{3}$ of the panel $b=1$ of Fig.~\ref{fig:transfer} stay below $r_{{\rm I},1}$ throughout the band, where $r_{1}<3.25$. Of the first three transfer functions, only the two pieces of the photon ring group then reach the emitting region inside the band, in $2.64<\xi<2.73$ and $3.30<\xi<3.57$, which amount to $24\%$ of its width. Figure~\ref{fig:transfer} shows these two intervals only up to $r=7$, that is, for $\xi<2.66$ in the first one and for $\xi>3.47$ in the second. These statements concern the support of each contribution in the image; its observed intensity depends in addition on the factor $g_{j}^{4}$ of Eq.~\eqref{eq:iobs}.

\section{Optical appearance}\label{sec:appearance}

\subsection{Face-on images}\label{sec:faceon}

For the observer on the axis, $k_{\phi}=0$ and the image depends on $\xi$ alone. The frequency ratio of gas on circular orbits reduces to
\begin{equation}
g_{\rm circ}=\sqrt{q_{i}(r)},
\label{eq:gfaceon}
\end{equation}
which combines the gravitational redshift and the transverse Doppler shift. At the ISCO of the eight colored exteriors it is between $0.565$ and $0.641$, below the Schwarzschild value $1/\sqrt{2}$.

The radial structure of the image follows from the ray classes of Sec.~\ref{sec:rays} and from the transfer functions of Sec.~\ref{sec:transfer}. For the observer on side 1 the image of a colored shell has four regions. For $\xi>\xi_{c,1}$ the rays are scattered and never probe $r<r_{{\rm ph},1}$, so this part of the image coincides with that of the colored black hole with the same $b$ and $r_{h1}$ and the same disk, including the lensing ring and the photon ring that accumulate at $\xi_{c,1}$ from outside. In the band~\eqref{eq:band} the rays are reflected: they meet the disk on the way in and can meet it again on the way out, after the return through the throat, while their crossings of the equatorial plane on side 2 contribute nothing. Which crossings lie on the disk follows from $n_{1}$, $n_{2}$ and $n_{3}$ (Fig.~\ref{fig:orbitnumber}), and their radii are those of Fig.~\ref{fig:transfer}. In a black hole the same impact parameters correspond to rays that end at the horizon, so that the contributions of the way out have no counterpart there. For $\xi_{a}<\xi<\zeta\,\xi_{c,1}$ the rays are transmitted after crossing the disk once, and the image contains only the direct image of the disk. Finally, the center $\xi<\xi_{a}$ is dark (Sec.~\ref{sec:transfer}). In the Schwarzschild control $\xi_{a}$ exceeds $\zeta\,\xi_{c,1}$: the region of transmitted rays that cross the disk is absent, and in the lowest $17\%$ of the band the first crossing falls on side 2. For $b=1$, the direct image alone occupies $2.12<\xi<2.54$ and the reflected band occupies $2.54<\xi<4.05$. These regions are those of a disk that emits down to the throat, as with $\mathcal{J}^{\rm ext}_{i}$. The profiles $\mathcal{J}^{\rm isco}_{i}$ and $\mathcal{J}^{\rm ph}_{i}$ remove from each contribution the part whose radius $r_{j}$ lies inside the ISCO or the photon sphere.

\begin{figure*}[tbp]
\begin{minipage}{\textwidth}
\centering
\includegraphics[width=\linewidth]{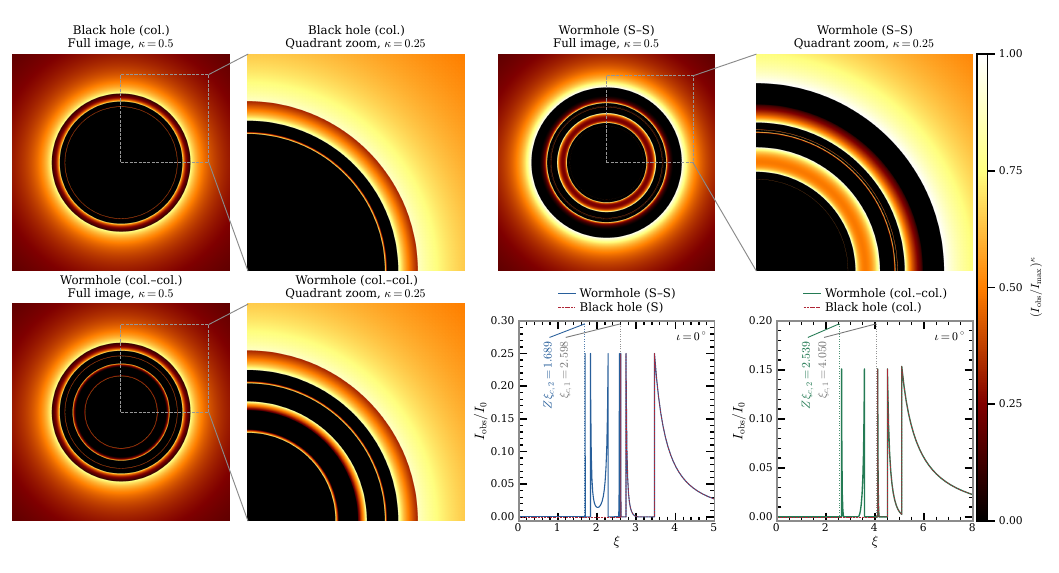}
\caption{Face-on appearance with the emission profile $\mathcal{J}^{\rm isco}_{1}$ of Eq.~\eqref{eq:jisco}, evaluated with the scales of the respective exterior of side 1, for the observer on side 1 and a disk on the observer's side that ends at $r=200$. Lengths are in units of $\ell_{\rm EYM}$, and $\iota=0^{\circ}$ denotes the face-on view, $\iota$ being the inclination of Sec.~\ref{sec:inclined}. Images, each as a full image and as an enlarged quadrant (dashed square): the black hole with the exterior of side 1 for $b=1$ and $r_{h1}=1$ [Black hole (col.)], the Schwarzschild control shell [Wormhole (S--S)] and the colored shell with $b=1$ [Wormhole (col.--col.)], both shells with $r_{h1}=1$, $r_{h2}=1.3$ and $a=1.4$. Lower right panels: $I_{\rm obs}/I_{0}$ of Eq.~\eqref{eq:iobs}, restricted to the first three crossings, for each shell (solid line) and for the black hole with its exterior of side 1 (dashed line), which for the control is the Schwarzschild black hole with $r_{h}=1$ [Black hole (S)]; the dotted lines mark $Z\,\xi_{c,2}$ and $\xi_{c,1}$. The images display $(I_{\rm obs}/I_{\max})^{\kappa}$, where $I_{\max}=0.250\,I_{0}$ is the largest value of the four curves and the exponent $\kappa$, given above each image, sets only the contrast. The full images extend to $\xi=8$ along the axes and the quadrants to $\xi=6.5$ in the colored cases, and to $\xi=5$ and $\xi=4$ in the Schwarzschild cases; the two intensity panels have different ranges on both axes.}
\label{fig:faceonisco}
\end{minipage}
\end{figure*}

\begin{figure*}[tbp]
\begin{minipage}{\textwidth}
\centering
\includegraphics[width=\linewidth]{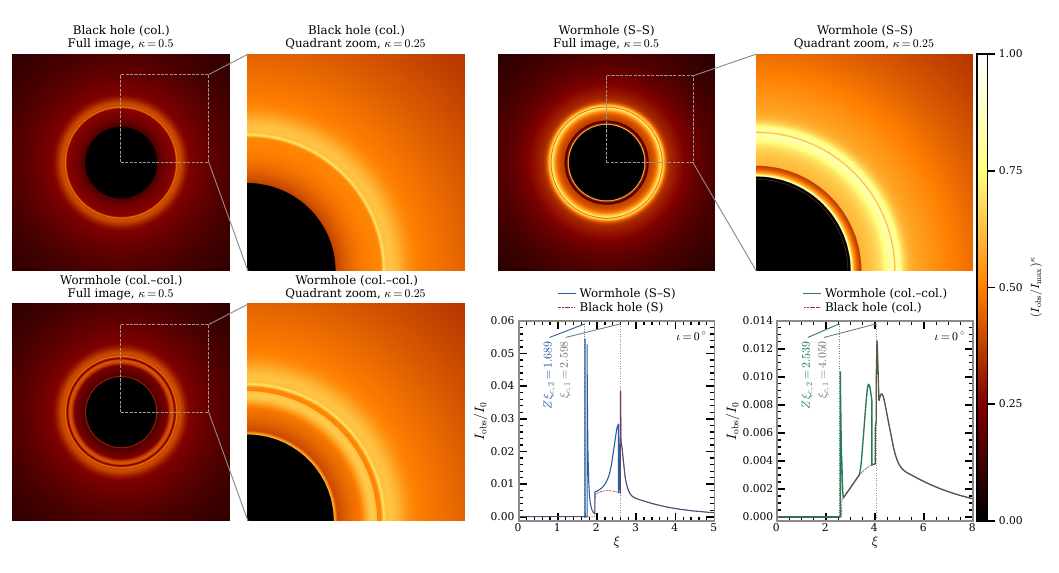}
\caption{Face-on appearance with the emission profile $\mathcal{J}^{\rm ph}_{1}$ of Eq.~\eqref{eq:jph}, evaluated with the scales of the respective exterior of side 1, for the observer on side 1 and a disk on the observer's side that ends at $r=200$, in units of $\ell_{\rm EYM}$. The cases, the arrangement of the panels, the line styles, the dotted lines and the windows are those of Fig.~\ref{fig:faceonisco}, and $I_{\rm obs}/I_{0}$ is again Eq.~\eqref{eq:iobs} restricted to the first three crossings. The images display $(I_{\rm obs}/I_{\max})^{\kappa}$ with $I_{\max}=0.0545\,I_{0}$, the largest value of the four curves, which belongs to the control shell. The two intensity panels have different ranges on both axes, and their vertical ranges differ from those of Fig.~\ref{fig:faceonisco}.}
\label{fig:faceonph}
\end{minipage}
\end{figure*}

\begin{figure*}[tbp]
\begin{minipage}{\textwidth}
\centering
\includegraphics[width=\linewidth]{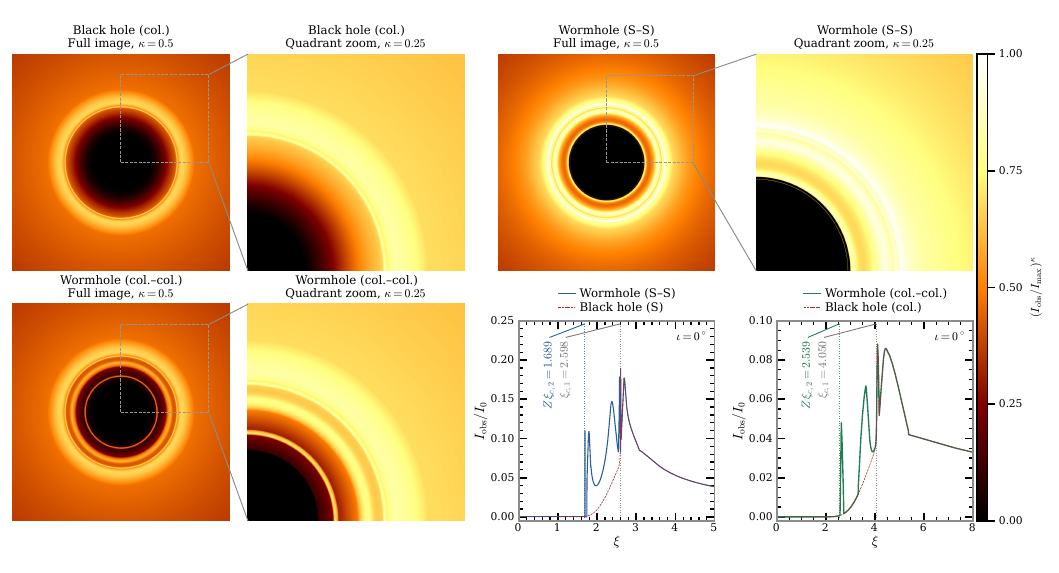}
\caption{Face-on appearance with the emission profile $\mathcal{J}^{\rm ext}_{1}$ of Eq.~\eqref{eq:jext}, evaluated with the scales of the respective exterior of side 1, for the observer on side 1 and a disk on the observer's side that ends at $r=200$, in units of $\ell_{\rm EYM}$. The disk of a shell starts at the throat, $r=a$, and that of a black hole extends down to the horizon. The cases, the arrangement of the panels, the line styles, the dotted lines and the windows are those of Fig.~\ref{fig:faceonisco}, and $I_{\rm obs}/I_{0}$ is again Eq.~\eqref{eq:iobs} restricted to the first three crossings. The images display $(I_{\rm obs}/I_{\max})^{\kappa}$ with $I_{\max}=0.189\,I_{0}$, the largest value of the four curves. The two intensity panels have different ranges on both axes, and their vertical ranges differ from those of Figs.~\ref{fig:faceonisco} and~\ref{fig:faceonph}.}
\label{fig:faceonext}
\end{minipage}
\end{figure*}

Figures~\ref{fig:faceonisco}, \ref{fig:faceonph} and~\ref{fig:faceonext} show the face-on appearance for the three emission profiles of Sec.~\ref{sec:gas}, for the observer on side 1 and $b=1$. Each figure compares the colored shell with the black hole that has its exterior of side 1 and the same disk, and repeats the comparison for the Schwarzschild control, whose profiles are evaluated with $M=r_{h1}/2$, $r_{\rm ph}=3r_{h1}/2$ and $r_{\rm I}=3r_{h1}$. The disk ends at $r=200$, so that a contribution whose transfer function recedes to infinity is cut where $r_{j}=200$. In the black holes the flow of Eq.~\eqref{eq:uplunge} and, with $\mathcal{J}^{\rm ext}_{1}$, the emission are continued down to the horizon, where the rays with $\xi<\xi_{c,1}$ end; the computation stops at $r=1.003\,r_{h1}$, where the observed intensity of the face-on profiles is below $10^{-11}I_{0}$. Since the face-on image depends on $\xi$ alone, each map is the curve of the same case rotated about the center of the image. The maps of a figure share the reference $I_{\max}$, so that their colors can be compared within a figure and not between figures, and the exponent $\kappa$ changes the contrast of a map without displacing any of its features.

The intensity is Eq.~\eqref{eq:iobs} truncated at $j\leq 3$, the orders of Fig.~\ref{fig:transfer}, in all the images of this work. This truncation is a choice. The orders retained are the direct image, the lensing ring and the photon ring of the classification of Ref.~\cite{Gralla2019Black}, and the second and third crossings of the reflected rays are those that form the lensing band and the photon ring group of the asymmetric shells studied before~\cite{Peng2021Observational,Guo2023Optical}, so that the reflected rays are compared order by order with those of the hairless shells. The higher orders are geometrically suppressed: by Eq.~\eqref{eq:nedge}, the successive orders of the rays that are not reflected occupy intervals of $\xi$ that shrink by the factor $e^{-\pi/\gamma_{1}}$, which is $0.14$ for $b=1$ and $e^{-\pi}=0.043$ in the control, and the crossings with $j\geq 4$ of these rays exist only within $0.4\%$ of $\xi_{c,1}$ ($0.03\%$ in the control). Where the gas emits at the photon sphere, moreover, the complete sum has no converged maximum next to the critical curve. With $\mathcal{J}^{\rm ph}_{1}$ and $\mathcal{J}^{\rm ext}_{1}$ each order adds a comparable amount there, so that the largest value of the intensity next to $\xi_{c,1}$ grows with the number of orders retained: with six orders it is $1.7$ and $1.08$ times that of the first three for $b=1$, and $2.2$ and $1.23$ times in the control. A peak value is therefore meaningful only for a stated order. Finally, Eq.~\eqref{eq:iobs} neglects absorption, an approximation that is least justified for the highest orders, since the light emitted at the $j$-th crossing traverses the disk at up to $j-1$ further crossings before it reaches the observer.

The truncation costs more for the shell than for the black hole. At the upper edge of the band~\eqref{eq:band} a reflected ray passes the photon sphere of side 1 twice, the case $p=2$ of Eq.~\eqref{eq:nedge}, and its successive orders shrink asymptotically only by the factor $e^{-\pi/(2\gamma_{1})}=0.37$ for $b=1$, so that the omitted crossings occupy a sizable part of the band. The fourth crossing lies on the disk, on the way out, for $2.542<\xi<2.551$ and $3.85<\xi<4.04$, which is $14\%$ of the band, against $56\%$ for the third crossing and $1\%$ for the fourth crossing in the control. For this reason the maxima and the dark intervals given for each profile are those of the sum over $j\leq 3$, and the contribution of the fourth crossing of the reflected rays is given with them.

The azimuths of Eq.~\eqref{eq:theta} are obtained by Simpson quadrature on cubic-spline interpolants of the metric functions, in a variable that removes the square-root singularity at a turning point, and the transfer functions by inversion of the accumulated azimuth on each branch. The impact parameter is sampled on grids refined geometrically toward each critical value, down to a relative distance $10^{-9}$, and intensities recomputed with an independent implementation of the quadratures agree to better than $10^{-6}I_{0}$. The inclined images of Sec.~\ref{sec:inclined} are computed on a polar grid of the image plane with $1440$ azimuths.

With $\mathcal{J}^{\rm isco}_{1}$ only gas on circular orbits emits, and by Eq.~\eqref{eq:gfaceon} its frequency ratio depends on the emission radius alone. Every term of Eq.~\eqref{eq:iobs} is then the same function of the emission radius, $q_{1}^{2}\,\mathcal{J}^{\rm isco}_{1}$, read at $r_{j}(\xi)$. This function jumps to its largest value at the ISCO, where $\mathcal{J}^{\rm isco}_{1}=1$, and decreases outward. Each contribution in Fig.~\ref{fig:faceonisco} is accordingly a ring with a sharp edge at the impact parameter where $r_{j}=r_{{\rm I},1}$ and with the same height, $q_{1}^{2}(r_{{\rm I},1})\,I_{0}$, which is $0.151\,I_{0}$ for $b=1$ ($g=0.623$) and $I_{0}/4$ in the control ($g=1/\sqrt{2}$). The rings differ in their widths, which follow the slopes of the transfer functions. For $b=1$ the curve of the black hole has three of them, the direct image, the lensing ring and the photon ring, with edges at $\xi=5.09$, $4.51$ and $4.11$ and widths at half maximum of $0.62$, $0.070$ and $0.007$. Inside $\xi=4.11$ the sum over three crossings vanishes. This radius is the image of the ISCO in the photon ring and exceeds $\xi_{c,1}=4.05$ by $1.5\%$. The images of the ISCO in the next two orders lie at $\xi=4.059$ and $\xi=4.052$, and the following ones accumulate at $\xi_{c,1}$, so that with all orders the dark area of the black hole extends to the critical curve.

The curve of the colored shell coincides with that of the black hole except inside the band~\eqref{eq:band}, where it has two additional rings, with edges at $\xi=2.64$ and $\xi=3.57$. They are the two pieces of the photon ring group of Fig.~\ref{fig:transfer}, that is, third crossings on the way out of reflected rays, the only contributions of the first three orders that reach $r>r_{{\rm I},1}$ inside the band (Sec.~\ref{sec:gas}). The sharp edge is the inner one in the first ring and the outer one in the second, because $r_{3}$ increases with $\xi$ on the first piece and decreases on the second. Their widths at half maximum are $0.008$ and $0.030$, that is, $1.2$ and $4.4$ times the width of the photon ring, so that the second ring is the more visible of the two in the maps. In the sum over three crossings the interval $3.57<\xi<4.11$, which contains the critical curve, is dark. This interval is not dark in the complete sum. The fourth crossing of the reflected rays places in it one more ring of the same height, with a sharp outer edge at $\xi=3.91$ and a width at half maximum of $0.008$, equal to that of the first of the two rings above, and the fifth crossing a narrower one, with its edge at $\xi=4.00$ and a width of $0.003$. On the lower piece of its support the fourth crossing gives a ring at $\xi=2.547$ whose width is $0.0005$. Figure~\ref{fig:faceonisco} does not include these rings.

In the control the three rings of the black hole have their edges at $\xi=3.47$, $2.74$ and $2.604$, and the shell adds three contributions of the first three orders inside its band, $1.69<\xi<2.60$. Two of them are the pieces of the photon ring group, with edges at $\xi=1.693$ and $\xi=2.57$. The third is the lensing band, which the colored shell with $b=1$ does not have (Sec.~\ref{sec:transfer}). The arch of $r_{2}$ lies above the ISCO for $1.83<\xi<2.28$ and crosses it at both ends, so that this contribution has two sharp edges of height $I_{0}/4$ and a minimum of $0.014\,I_{0}$ between them, where the arch reaches its largest radius. It is the broad ring with two bright rims in the map of the control shell. At half maximum, the direct image, the lensing ring and the photon ring of the colored case are $2.3$, $4.2$ and $11$ times wider than those of the control. These factors combine the wider higher-order images of the colored exterior (Sec.~\ref{sec:transfer}) with the larger decay length $M_{1}$ of the profile. The height of the rings is lower by the factor $0.60$, the fourth power of the ratio between the frequency ratios at the two ISCOs.

The profile $\mathcal{J}^{\rm ph}_{1}$ brings in the plunging gas between the photon sphere and the ISCO, where it is largest and where the frequency ratio is Eq.~\eqref{eq:gplunge} with $k_{\phi}=0$. At the inner edge $\mathcal{J}^{\rm ph}_{1}=1$, and the step with which a contribution starts in Fig.~\ref{fig:faceonph} equals $g^{4}$ of the gas at the photon sphere. This value depends on the ray through the sign $s$ and through $\mathcal{R}_{1}$ of Eq.~\eqref{eq:radfun}, which at the photon sphere decreases from unity for the radial ray to zero at $\xi=\xi_{c,1}$. For $b=1$ the direct image starts at $\xi=2.64$ with a step of only $0.0012\,I_{0}$, since the photon leaves the infalling gas outward ($s=+1$) and $g=0.185$. The lensing ring and the photon ring start at $\xi=4.007$ and $\xi=4.0496$, both below $\xi_{c,1}=4.0505$, with $g=0.223$ and $0.232$, close to the value $A_{1}/\mathcal{E}_{{\rm I},1}=0.234$ that corresponds to $\mathcal{R}_{1}=0$. The first piece of the photon ring group starts at $\xi=2.58$ with $s=-1$, $g=0.319$ and a step of $0.0103\,I_{0}$, which is $8.7$ times the step with which the direct image starts.

The direct image of the black hole is therefore faint. It rises slowly to $0.0038\,I_{0}$ at $\xi=4.23$, and the largest value of the sum over three crossings, $0.0126\,I_{0}$ at $\xi=4.08$, belongs to a narrow ring next to the critical curve, where the three contributions overlap with shares of $30\%$, $28\%$ and $42\%$ for $j=1$, $2$ and $3$. The shell has the same curve outside the band. Inside the band the two pieces of the photon ring group give a narrow ring at $\xi=2.58$, which reaches $82\%$ of that value, and a broader one, in which the intensity rises to $0.0095\,I_{0}$ at $\xi=3.74$, $75\%$ of that value, with $0.0059\,I_{0}$ from the third crossing and $0.0036\,I_{0}$ from the direct image. The third crossing ends at $\xi=3.87$, where $r_{3}$ returns to the photon sphere and the intensity drops by $0.0046\,I_{0}$. Between the two rings only the direct image remains. The fourth crossing, which Fig.~\ref{fig:faceonph} does not include, adds a third ring between the broader one and the critical curve: it contributes up to $0.0055\,I_{0}$ at $\xi=3.95$, where the sum over three crossings is $0.0038\,I_{0}$, and it ends at $\xi=4.01$, where $r_{4}$ reaches the photon sphere. Its lower piece starts at $\xi=2.543$ with a step of $0.0105\,I_{0}$, close to that of the ring at $\xi=2.58$, so that the dark center of the shell ends at $\xi=2.58$ only in the truncated sum.

In the control the same dependence on $s$ makes a contribution of the reflected rays the brightest feature of Fig.~\ref{fig:faceonph}. The sum over three crossings of the black hole reaches $0.0386\,I_{0}$ at $\xi=2.599$, next to $\xi_{c,1}$, whereas that of the shell reaches $0.0545\,I_{0}$ at $\xi=1.691$, at the start of the first piece of the photon ring group ($g=0.483$), which is larger by the factor $1.41$. This ordering holds for the truncated sums only, since next to $\xi_{c,1}$ the fourth order raises the value of the black hole to $0.054\,I_{0}$ and the fifth to $0.070\,I_{0}$, in intervals of $\xi$ narrower than $10^{-3}$ and $10^{-4}$. The lensing band is again bounded by two steps, where the arch of $r_{2}$ crosses the photon sphere, now of different heights: $0.0527\,I_{0}$ at $\xi=1.744$ ($g=0.479$) and $0.0209\,I_{0}$ at $\xi=2.546$ ($g=0.380$), since $\mathcal{R}_{1}$ is smaller at the upper end. Between them the arch takes the crossing to radii where the profile is small, and the intensity falls to about $10^{-3}I_{0}$ before the direct image sets in at $\xi=1.94$. For $b=1$ the ring at the lower end of the band remains below the maximum that the shell shares with the black hole, and no lensing band is present.

With $\mathcal{J}^{\rm ext}_{1}$ the whole retained disk emits, and no contribution starts with a bright edge. The profile equals $0.975$ at the throat, but the direct image of the colored shell starts at $\xi_{a}=2.12$ with a step of $2.5\times 10^{-5}I_{0}$, because of the low frequency ratio of the gas that plunges next to the throat. On circular orbits $q_{1}^{2}\,\mathcal{J}^{\rm ext}_{1}$ decreases outward from $0.043$ at the ISCO, and inside the ISCO the decrease of $g^{4}$ toward the throat outweighs the growth of the profile after a short distance. Every contribution in Fig.~\ref{fig:faceonext} therefore has a smooth maximum where it images the gas somewhat inside the ISCO, and for $b=1$ the five maxima lie between $0.043\,I_{0}$ and $0.047\,I_{0}$. The curve of the black hole rises from $\xi\approx 1.7$, where the direct image reaches the horizon, and stays below $1\%$ of its maximum up to $\xi\approx 2.6$. In the sum over three crossings it has two maxima of similar height, $0.0882\,I_{0}$ at $\xi=4.10$, where the photon ring, the direct image and the lensing ring contribute $51.4\%$, $40.1\%$ and $8.5\%$, and $0.0859\,I_{0}$ at $\xi=4.44$, next to the maximum of the lensing ring. Farther out the intensity decays slowly, following the $r^{-1}$ tail of the profile, and at $\xi=8$ it is still $37\%$ of the maximum.

The removal of the region $r<a$ has almost no effect on this image. The light that the black hole receives from the gas between the horizon and the throat radius appears in the direct image for $\xi<\xi_{a}$ and stays below $3\times 10^{-5}I_{0}$, and the contributions that the two objects have in common differ by less than $10^{-4}I_{0}$ at all impact parameters. The difference between the two curves is thus the contribution of the reflected rays, which in Fig.~\ref{fig:faceonext} consists of the two pieces of the photon ring group. The intensity of the shell has a maximum of $0.048\,I_{0}$ at $\xi=2.62$ and one of $0.067\,I_{0}$ at $\xi=3.62$, which are $54\%$ and $76\%$ of the largest value of the sum over three crossings, and at $\xi=3.5$ it is $3.2$ times that of the black hole. Between the two pieces both objects show only the direct image, with $0.0048\,I_{0}$ at $\xi=3$. In the maps the brightness of the black hole increases smoothly from the center to the critical curve, whereas the shell shows two rings inside it. The fourth crossing, which is not included, adds up to $0.046\,I_{0}$ at $\xi=3.92$, where the sum over three crossings is $0.033\,I_{0}$, and thus a third ring between the second one and the critical curve. The corners of the curves at $\xi=4.17$ and $\xi=5.37$ are steps of $0.0017\,I_{0}$, $1.9\%$ of the maximum, at which the photon ring and the lensing ring reach the outer edge of the disk. The curve of the shell has two more steps of the same height, at $\xi=2.73$ and $\xi=3.31$, where the two pieces of the photon ring group reach that edge. All of them are absent for an unbounded disk, in which these contributions go to zero continuously.

In the control the sums over three crossings of the black hole and of the shell have the same maximum, $0.189\,I_{0}$ at $\xi=2.602$, and the reflected band is filled by the lensing band, which extends over $1.74<\xi<2.57$. The curve of the shell has maxima of $0.110\,I_{0}$ at $\xi=1.692$, from the first piece of the photon ring group, of $0.147\,I_{0}$ at $\xi=2.38$, from the lensing band and the direct image, and of $0.179\,I_{0}$ at $\xi=2.574$, the upper end of the lensing band, from the second piece of the group and the direct image, and it exceeds the curve of the black hole by the factors $57$, $2.9$ and $1.7$ at $\xi=1.75$, $2.2$ and $2.5$. The direct image of the control shell starts at $\xi_{a}=1.84$ with a step of $0.0028\,I_{0}$, about a hundred times that of the colored shell, and the light removed with the region $r<a$ is correspondingly larger, up to $0.0065\,I_{0}$ in the contributions that the two objects share, which is $3.5\%$ of the maximum.

For $b=1$ and for the three profiles, the sum over the first three crossings for the shell thus differs from that for the black hole with the same exterior only inside the critical curve $\xi_{c,1}$, and the difference comes from the third crossings of the reflected rays. It consists of two rings, the first at $\xi=2.58$ to $2.64$ and the second at $\xi=3.57$ to $3.74$, depending on the profile, whose heights, relative to the largest value of that sum, are $98\%$ for $\mathcal{J}^{\rm isco}_{1}$, $82\%$ and $75\%$ for $\mathcal{J}^{\rm ph}_{1}$, and $54\%$ and $76\%$ for $\mathcal{J}^{\rm ext}_{1}$. The fourth crossing of the same rays, which Figs.~\ref{fig:faceonisco}--\ref{fig:faceonext} do not include, adds a third ring between the second one and the critical curve, at $\xi=3.91$ to $3.95$, in which the intensity reaches $0.151\,I_{0}$, $0.0092\,I_{0}$ and $0.079\,I_{0}$ for the three profiles. These values are comparable with those of the two rings shown, so that the truncation at three crossings underestimates the light of the reflected rays for $3.85<\xi<\xi_{c,1}$. The lensing band, which is the widest contribution of the reflected rays in the control, is absent, in agreement with $n_{2}>3/4$ throughout the band (Sec.~\ref{sec:rays}). The size of the central dark area depends on the profile and on the object. For the black hole it extends to the critical curve with $\mathcal{J}^{\rm isco}_{1}$ and to $\xi=2.64$ with $\mathcal{J}^{\rm ph}_{1}$, and with $\mathcal{J}^{\rm ext}_{1}$ the intensity stays below $1\%$ of the maximum of the truncated sum up to $\xi\approx 2.6$. For the shell the first ring of the truncated sum starts at $\xi=2.64$, $2.58$ and $2.57$ for the three profiles, and the higher orders add narrower rings down to the lower edge of the band, $Z\,\xi_{c,2}=2.54$. The same exterior geometry therefore gives central depressions of different sizes, set by the emission and by the transfer functions and not by the critical curves alone, as in black-hole images~\cite{Gralla2019Black,Chael2021Observing}. With $\mathcal{J}^{\rm isco}_{1}$ the reflected rings confine the dark area of the shell to a region well inside that of the black hole, a reduction of the central depression also reported for asymmetric shells in Palatini $f(R)$ gravity~\cite{Macedo2026Multiphoton}. These results refer to a disk on the observer's side and to the configuration $r_{h1}=1$, $r_{h2}=1.3$ and $a=1.4$ with $b=1$.

For the observer on side 2, with the disk on side 2, there is no reflected band. Outside $\xi_{c,2}$ the image is that of the colored black hole with horizon radius $r_{h2}$; inside it every ray is transmitted, the region $\xi_{a}<\xi<\xi_{c,2}$ contains the crossings of the disk that precede the throat and the center $\xi<\xi_{a}$ is dark. The photon sphere of side 1 is not imaged as a separate critical curve, because the rays that would approach it have $\xi>\xi_{c,2}$ and are scattered on side 2 before reaching the throat.

\subsection{Inclined images}\label{sec:inclined}

Let the line of sight make an angle $\iota$ with the axis of the disk, $0\leq\iota<\pi/2$. In Cartesian coordinates $(x,y,z)$ adapted to the disk, with the $z$ axis along its axis, the direction of the observer is $\mathbf{e}_{\rm obs}=(\sin\iota,0,\cos\iota)$. The image plane is spanned by $\mathbf{e}_{\bar{x}}=(0,1,0)$ and $\mathbf{e}_{\bar{y}}=(-\cos\iota,0,\sin\iota)$, the latter being the projection of the axis, and a point of the image has polar coordinates $(\xi,\chi)$ with $\bar{x}=\xi\cos\chi$ and $\bar{y}=\xi\sin\chi$. The ray received at $(\xi,\chi)$ moves in the plane spanned by $\mathbf{e}_{\rm obs}$ and $\mathbf{e}_{\chi}\equiv\cos\chi\,\mathbf{e}_{\bar{x}}+\sin\chi\,\mathbf{e}_{\bar{y}}$, and the direction of the point of the backward ray with accumulated azimuth $\psi$ is $\cos\psi\,\mathbf{e}_{\rm obs}+\sin\psi\,\mathbf{e}_{\chi}$. The ray meets the equatorial plane when the $z$ component of this direction vanishes,
\begin{equation}
\cos\iota\,\cos\psi+\sin\iota\,\sin\chi\,\sin\psi=0,
\label{eq:crossing}
\end{equation}
whose solutions are
\begin{equation}
\psi_{j}=\psi_{c}+(j-1)\pi,\qquad \tan\psi_{c}=-\frac{\cot\iota}{\sin\chi},
\label{eq:psij}
\end{equation}
with $0<\psi_{c}<\pi$. For $\iota=0$ one recovers $\psi_{c}=\pi/2$ and Eq.~\eqref{eq:faceon}. The transfer functions $r_{j}(\xi,\chi)$, the sides $i_{j}$ and the signs $\epsilon_{j}$ are obtained from Eqs.~\eqref{eq:branchin}--\eqref{eq:branchout} with these values of $\psi_{j}$; the ray classes and the critical impact parameters do not depend on $\iota$, so the critical curves remain circles, of radius $\xi_{c,o}$ and, when the reflected band exists, of radius $\mathcal{Z}_{f}\,\xi_{c,f}$.

The angular momentum of the photon is $\xi\,\mathbf{e}_{\chi}\times\mathbf{e}_{\rm obs}$ per unit energy at the observer, and its component along the axis is
\begin{equation}
k_{\phi}=-\xi\,\sin\iota\,\cos\chi.
\label{eq:kphi}
\end{equation}
It is conserved along the ray and across the shell. Inserted in Eqs.~\eqref{eq:gcirc} and~\eqref{eq:gplunge}, it produces the azimuthal Doppler asymmetry of the image: for gas on circular orbits,
\begin{equation}
g_{\rm circ}=\frac{\sqrt{q_{i}}}{1+\Omega_{i}\,\xi\,\sin\iota\,\cos\chi},
\label{eq:gcircinc}
\end{equation}
so the half of the image with $\cos\chi<0$, where the gas approaches the observer, is brighter. Since $k_{\phi}$ is conserved across the shell, the same expression holds at the crossings that follow the return through the throat. The observed intensity is given by Eq.~\eqref{eq:iobs} with the inclined transfer functions; it is not a projection of the face-on image. To compare images we use the two integrated profiles
\begin{equation}
\begin{split}
\mathcal{I}_{\chi}(\xi)&=\int_{0}^{2\pi}I_{\rm obs}(\xi,\chi)\,d\chi,\\
\mathcal{I}_{\xi}(\chi)&=\int_{0}^{\xi_{\max}}I_{\rm obs}(\xi,\chi)\,d\xi,
\end{split}
\label{eq:profiles}
\end{equation}
where $\xi_{\max}$ is the radius of the field of view. The first profile displays the radial position of the rings and the second the azimuthal asymmetry; neither is the total flux.

\begin{figure*}[tbp]
\begin{minipage}{\textwidth}
\centering
\includegraphics[width=\linewidth]{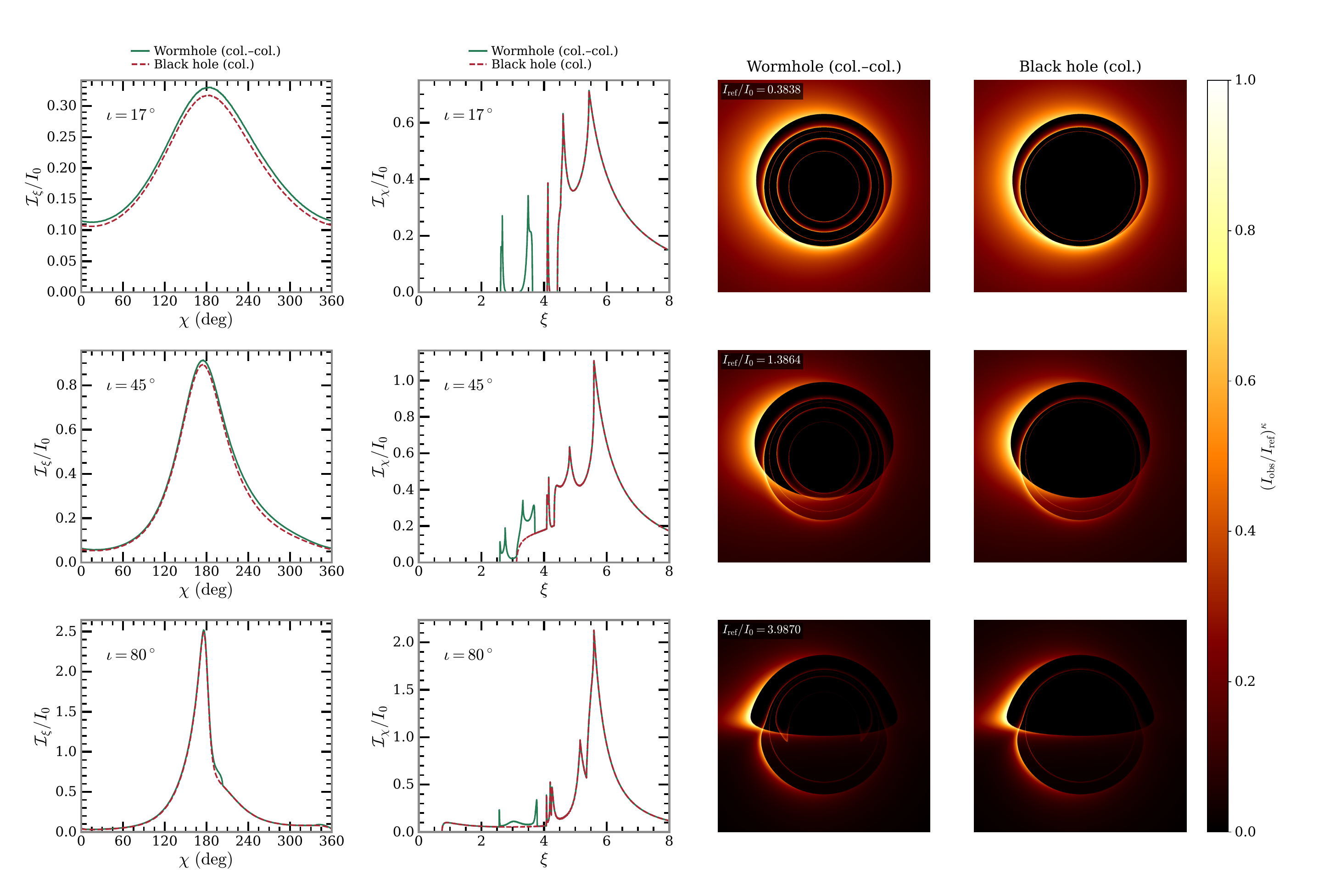}
\caption{Inclined images and integrated profiles with the emission profile $\mathcal{J}^{\rm isco}_{1}$ of Eq.~\eqref{eq:jisco}, for the observer on side 1 and $b=1$, with $r_{h1}=1$, $r_{h2}=1.3$ and $a=1.4$, and for a disk on the observer's side that ends at $r=200$, in units of $\ell_{\rm EYM}$. The rows correspond to $\iota=17^{\circ}$, $45^{\circ}$ and $80^{\circ}$. First and second columns: the integrated profiles $\mathcal{I}_{\xi}(\chi)$ and $\mathcal{I}_{\chi}(\xi)$ of Eq.~\eqref{eq:profiles} with $\xi_{\max}=8$, in units of $I_{0}$, for the colored shell [solid lines, Wormhole (col.--col.)] and for the black hole with its exterior of side 1 and the same disk [dashed lines, Black hole (col.)]. Third and fourth columns: the images of the two objects for $|\bar{x}|\leq 8$ and $|\bar{y}|\leq 8$, with $\bar{x}$ increasing to the right and $\bar{y}$ upward. They display $(I_{\rm obs}/I_{\rm ref})^{\kappa}$ with $\kappa=0.5$, where the reference $I_{\rm ref}$ is the largest pixel of the two images of a row and is written in the first of them. The intensity $I_{\rm obs}$ is Eq.~\eqref{eq:iobs} restricted to the first three crossings. The vertical ranges of the profiles differ from row to row.}
\label{fig:inclinedisco}
\end{minipage}
\end{figure*}

Figure~\ref{fig:inclinedisco} shows the images and the integrated profiles for $\mathcal{J}^{\rm isco}_{1}$ at three inclinations, for the observer on side 1 and $b=1$. Each figure of this section compares the colored shell with the black hole that has its exterior of side 1 and the same emission profile, without the Schwarzschild control. As in Figs.~\ref{fig:faceonisco}--\ref{fig:faceonext}, the intensity is the sum over $j\leq 3$, and the effect of the crossings with $j\geq 4$ on the integrated profiles is given with each profile. The gas approaches the observer in the left half of an image, $\cos\chi<0$, and the far side of the disk is seen in the upper half, $\sin\chi>0$. The reference $I_{\rm ref}$ is fixed row by row, so that the colors can be compared between the two images of a row and not between rows or figures. It is the largest pixel of the row and lies up to $1.5\%$ below the largest intensity on the grid of image points, which is the value given in the text as the largest value of an image. The two profiles of Eq.~\eqref{eq:profiles} enclose the same area, the integral of $I_{\rm obs}$ over the field of view with the measure $d\xi\,d\chi$. The share of a contribution is its fraction of this area. The flux received from the field of view has the measure $\xi\,d\xi\,d\chi$ and is given separately.

With $\mathcal{J}^{\rm isco}_{1}$ only the gas on circular orbits emits, and the two effects of the inclination can be followed on the image of the ISCO. The first one is geometric. In the direct image the ISCO appears where $r_{1}(\xi,\chi)=r_{{\rm I},1}$, at an impact parameter that depends on $\chi$ through $\psi_{c}$ of Eq.~\eqref{eq:psij}. On the horizontal axis of the image $\psi_{c}=\pi/2$ at every inclination, and the edge of the direct image keeps its face-on position, $\xi=5.09$. On the vertical axis $\psi_{c}=\pi/2+\iota$ at $\chi=90^{\circ}$ and $\psi_{c}=\pi/2-\iota$ at $\chi=270^{\circ}$, and the edge lies at $\xi=5.43$, $5.59$ and $5.36$ above the center and at $\xi=4.53$, $3.12$ and $0.74$ below it, for $\iota=17^{\circ}$, $45^{\circ}$ and $80^{\circ}$. The dark area enclosed by the direct image is thus displaced upward, and at $\iota=80^{\circ}$ the near side of the disk is seen in front of the lower half of the critical curve. The second effect is the Doppler shift of Eq.~\eqref{eq:gcircinc}. At the edge of the direct image on the approaching side, $\chi=180^{\circ}$, the frequency ratio increases from its face-on value, $0.623$, to $0.736$, $0.989$ and $1.285$, and the height of the edge from $0.151\,I_{0}$ to $0.293\,I_{0}$, $0.957\,I_{0}$ and $2.73\,I_{0}$. On the receding side, $\chi=0$, the height decreases to $0.085\,I_{0}$, $0.043\,I_{0}$ and $0.029\,I_{0}$. The largest value of an image lies in its left half in the three rows, and $I_{\rm ref}$ grows from $0.38\,I_{0}$ to $1.39\,I_{0}$ and $3.99\,I_{0}$.

The azimuthal profile $\mathcal{I}_{\xi}(\chi)$ summarizes this asymmetry. Its maximum lies within $5.5^{\circ}$ of $\chi=180^{\circ}$ and its minimum between $\chi=11^{\circ}$ and $\chi=22^{\circ}$. For the shell the maximum is $0.33\,I_{0}$, $0.91\,I_{0}$ and $2.52\,I_{0}$ at the three inclinations, and its ratio to the minimum is $2.9$, $16$ and $78$; for the black hole this ratio is $3.0$, $17$ and $82$. In the black hole the direct image supplies $89\%$, $89\%$ and $78\%$ of the area under the profile, the second crossing $10\%$, $11\%$ and $21\%$, and the third about $1\%$. The second crossing gains weight with the inclination because the lensing ring opens into the broad arc that surrounds the central object from below. At $\iota=80^{\circ}$, $90\%$ of its contribution to $\mathcal{I}_{\xi}$ comes from the lower half of the image, against $25\%$ for the direct image, and at $\chi=225^{\circ}$ it supplies $75\%$ of the profile.

In the radial profile $\mathcal{I}_{\chi}(\xi)$ the steps of Fig.~\ref{fig:faceonisco} become cusps. Since the image of the ISCO in a given order is no longer a circle, the contribution of that order sets in over the interval of $\xi$ covered by its edge. For $\iota=17^{\circ}$ and $45^{\circ}$ the profile has its maximum at the edge of the direct image at $\chi=90^{\circ}$, $\xi=5.43$ and $\xi=5.59$, and for $\iota=80^{\circ}$ the direct image extends inward to $\xi=0.74$. The profiles of the shell and of the black hole coincide outside the band~\eqref{eq:band}, as in the face-on case, since the ray classes do not depend on $\iota$. Inside the band the shell adds the third crossings of the reflected rays that follow the return through the throat, which are luminous for $2.61<\xi<3.63$, $2.59<\xi<3.71$ and $2.57<\xi<3.78$ at the three inclinations. They are the two rings of Fig.~\ref{fig:faceonisco}, whose edges lie at $\xi=2.64$ and $\xi=3.57$ for $\iota=0$. At $\iota=17^{\circ}$ and $45^{\circ}$ the rings are closed, and $\mathcal{I}_{\chi}$ shows them as peaks at $\xi=2.67$ and $3.49$ and at $\xi=2.59$, $2.76$, $3.33$ and $3.68$. At $\iota=80^{\circ}$ they are open: no third crossing after the return is luminous for $203^{\circ}<\chi<337^{\circ}$. In this interval $\psi_{c}<24.3^{\circ}$, the crossing takes place at $\psi_{c}+2\pi$, earlier along the returning ray than at the other azimuths, and its radius is smaller than $r_{{\rm I},1}$. The end of the arcs at $\chi=203^{\circ}$ is the corner of $\mathcal{I}_{\xi}$ in the bottom row.

Relative to the direct image, the reflected rings are fainter than in the face-on image, where all the rings have the same height. Their largest intensity is $0.24\,I_{0}$, $0.50\,I_{0}$ and $0.93\,I_{0}$, on the approaching side and at $3.57\leq\xi\leq 3.64$, which is $61\%$, $36\%$ and $23\%$ of the largest value of the image. The reason is that Eq.~\eqref{eq:gcircinc} contains the impact parameter of the image point: for the same emission radius and the same $\chi$ with $\cos\chi<0$ the frequency ratio increases with $\xi$, and the reflected rings image the ISCO at smaller $\xi$ than the direct image does. The reflected rays supply $4.8\%$, $4.7\%$ and $2.4\%$ of the area under the profiles of the shell, the flux from the field of view exceeds that of the black hole by $2.9\%$, $2.8\%$ and $1.5\%$, and the maximum of $\mathcal{I}_{\xi}$ exceeds that of the black hole by $4.0\%$, $2.3\%$ and $1.1\%$. With $\mathcal{J}^{\rm isco}_{1}$ the two objects are therefore distinguished by the thin rings inside the critical curve, which the images show, and only weakly by the integrated profiles. The crossings with $j\geq 4$ raise $\mathcal{I}_{\xi}$ of the shell by about $2\%$, $3\%$ and $5\%$ at most and that of the black hole by less than $0.6\%$. In $\mathcal{I}_{\chi}$ they add thin rings, which Fig.~\ref{fig:inclinedisco} does not include. The highest one lies at $\xi=3.89$, $4.06$ and $4.05$ for the three inclinations and adds $0.37\,I_{0}$, $0.27\,I_{0}$ and $0.41\,I_{0}$, that is, $52\%$, $24\%$ and $19\%$ of the maximum of the profile of the figure. At $\iota=17^{\circ}$ and $80^{\circ}$ it belongs to the reflected rays and is absent in the black hole, and at $\iota=45^{\circ}$ it lies just outside $\xi_{c,1}$ and is common to the two objects.

The inclination also changes the crossings that follow the return. By Eq.~\eqref{eq:psij} the $j$-th crossing takes place when the accumulated orbit number equals $\psi_{c}/2\pi+(j-1)/2$, which replaces the level $(2j-1)/4$ in the rule of Sec.~\ref{sec:rays}: for a reflected ray this crossing lies on the disk after the return if $n_{2}<\psi_{c}/2\pi+(j-1)/2<n_{3}$. For $\iota=0$ the second crossing is at $3/4$, which for $b=1$ is below $n_{2}$ in the whole band, so that it never follows the return. In the upper half of an inclined image $\psi_{c}>\pi/2$, and the second crossing follows the return where $\psi_{c}>2\pi(n_{2}-1/2)$, the upper condition being met because $\psi_{c}<\pi$ and $n_{3}>1$ in the whole band. With the minimum of $n_{2}$ for $b=1$, $0.757$, this requires $\psi_{c}>92.6^{\circ}$, that is, $\sin\chi>0.045\cot\iota$, which holds in the upper half of the image except within $8.5^{\circ}$, $2.6^{\circ}$ and $0.5^{\circ}$ of the horizontal axis for the three inclinations. The inclination thus restores, in the upper half of the image and over part of the reflected band, the lensing band that the colored shell with $b=1$ lacks in the face-on view. Whether this band is seen depends on the inner edge of the profile. With $\mathcal{J}^{\rm isco}_{1}$ the crossing lies inside the ISCO wherever it exists, and it contributes nothing to Fig.~\ref{fig:inclinedisco}. With $\mathcal{J}^{\rm ext}_{1}$ it is luminous wherever it exists, and with $\mathcal{J}^{\rm ph}_{1}$ where it lies outside the photon sphere.

\begin{figure*}[tbp]
\begin{minipage}{\textwidth}
\centering
\includegraphics[width=\linewidth]{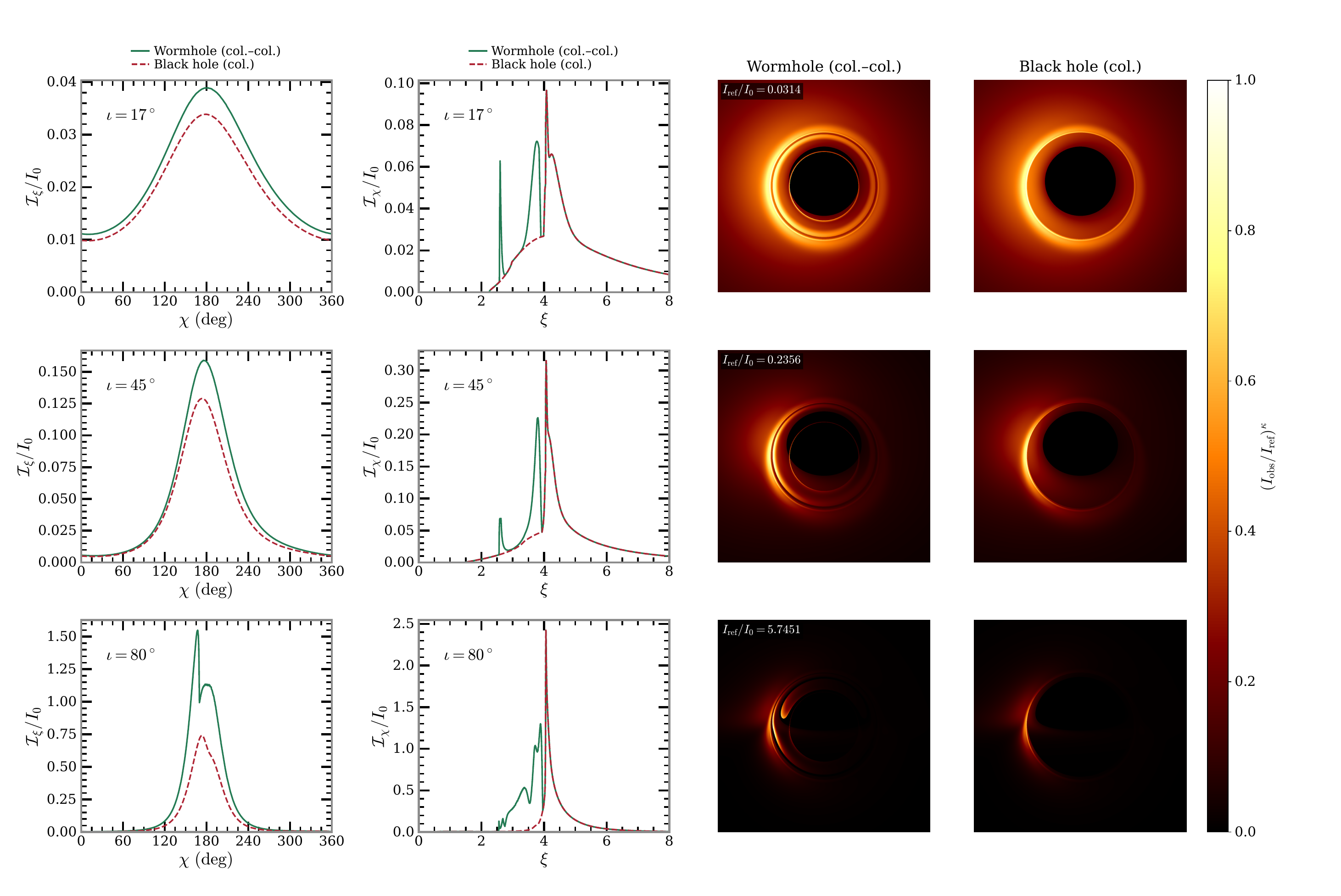}
\caption{Inclined images and integrated profiles with the emission profile $\mathcal{J}^{\rm ph}_{1}$ of Eq.~\eqref{eq:jph}, for the observer on side 1 and $b=1$, with $r_{h1}=1$, $r_{h2}=1.3$ and $a=1.4$, and for a disk on the observer's side that ends at $r=200$, in units of $\ell_{\rm EYM}$. The rows, the columns, the line styles, the window of the images, $\xi_{\max}$, $\kappa$ and the rule that fixes $I_{\rm ref}$ are those of Fig.~\ref{fig:inclinedisco}, and $I_{\rm obs}$ is again Eq.~\eqref{eq:iobs} restricted to the first three crossings. The vertical ranges of the profiles differ from row to row and from those of Fig.~\ref{fig:inclinedisco}.}
\label{fig:inclinedph}
\end{minipage}
\end{figure*}

The profiles $\mathcal{J}^{\rm ph}_{1}$ and $\mathcal{J}^{\rm ext}_{1}$ add the emission of the gas that plunges from the ISCO with the four-velocity of Eq.~\eqref{eq:uplunge}, whose frequency ratio is Eq.~\eqref{eq:gplunge} with $k_{\phi}$ of Eq.~\eqref{eq:kphi}. With $\mathcal{J}^{\rm ph}_{1}$ the brightest gas lies next to the photon sphere, and the direct image shows it with a low frequency ratio (Sec.~\ref{sec:faceon}). In the black hole of Fig.~\ref{fig:inclinedph} the light is concentrated next to the critical curve. The profile $\mathcal{I}_{\chi}$ has a single peak, at $\xi=4.08$, $4.07$ and $4.06$ for $\iota=17^{\circ}$, $45^{\circ}$ and $80^{\circ}$, just outside $\xi_{c,1}=4.05$, and the second and third crossings together supply $20\%$, $29\%$ and $56\%$ of the area under the profile, against $11\%$, $11\%$ and $22\%$ with $\mathcal{J}^{\rm isco}_{1}$. The maximum of $\mathcal{I}_{\xi}$ lies within $7^{\circ}$ of $\chi=180^{\circ}$ and grows from $0.034\,I_{0}$ to $0.13\,I_{0}$ and $0.74\,I_{0}$.

The shell has the same image outside the band~\eqref{eq:band} and adds inside it the third crossings that follow the return through the throat. Unlike with $\mathcal{J}^{\rm isco}_{1}$, they are luminous at every azimuth at the three inclinations, since the crossing has to lie outside the photon sphere only. At $\iota=17^{\circ}$ and $45^{\circ}$ they are the two rings of Fig.~\ref{fig:faceonph}, which $\mathcal{I}_{\chi}$ shows as peaks at $\xi=2.60$ and $3.77$ and at $\xi=2.63$ and $3.80$. The second peak reaches $75\%$ and $72\%$ of the maximum of the profile, and the two rings supply $12\%$ and $18\%$ of the area under the profiles. At these inclinations the second crossings after the return lie inside the photon sphere and are dark. At $\iota=80^{\circ}$ the third crossings supply $29\%$, and the second crossings that follow the return, which are luminous for $10.5^{\circ}<\chi<169.5^{\circ}$ and $2.75<\xi<3.57$, add $17\%$. The latter form the bright arc above and to the left of the center of the image. In the sum over three crossings their largest intensity is $2.9\,I_{0}$, at $\xi=3.29$ and $\chi=167.5^{\circ}$, and the largest value of the image, $5.8\,I_{0}$ at $\xi=3.85$ and $\chi=182.5^{\circ}$, belongs to a third crossing after the return, whereas the largest value in the image of the black hole is $3.5\,I_{0}$, next to the critical curve. The image of the black hole therefore looks faint in the bottom row, where $I_{\rm ref}$ is set by the shell. The profile $\mathcal{I}_{\xi}$ of the shell reaches $1.55\,I_{0}$ at $\chi=167^{\circ}$ and falls from $1.38\,I_{0}$ to $1.00\,I_{0}$ between $\chi=169^{\circ}$ and $\chi=170^{\circ}$, where the second crossings after the return end.

The crossings with $j\geq 4$, which Fig.~\ref{fig:inclinedph} does not include, raise $\mathcal{I}_{\xi}$ of the shell by at most $6\%$, $12\%$ and $25\%$ and the area under its profiles by $5\%$, $8\%$ and $15\%$; for the black hole the two increases stay below $2.5\%$ and $1.3\%$. Next to $\xi_{c,1}$ the successive orders pile up, as in Fig.~\ref{fig:faceonph}, and with the crossings beyond the third retained $\mathcal{I}_{\chi}$ keeps growing as the impact parameter approaches $\xi_{c,1}$. On a grid of impact parameters whose nearest point lies at a relative distance $10^{-9}$ from $\xi_{c,1}$, the largest intensity is then $13.8\,I_{0}$ for the shell and $12.9\,I_{0}$ for the black hole at $\iota=80^{\circ}$, values that depend on the resolution and are not converged maxima. The largest values of the images and the height of the peak of $\mathcal{I}_{\chi}$ next to $\xi_{c,1}$ are therefore properties of the truncated sum, whereas the integrated quantities change by the amounts just given.

\begin{figure*}[tbp]
\begin{minipage}{\textwidth}
\centering
\includegraphics[width=\linewidth]{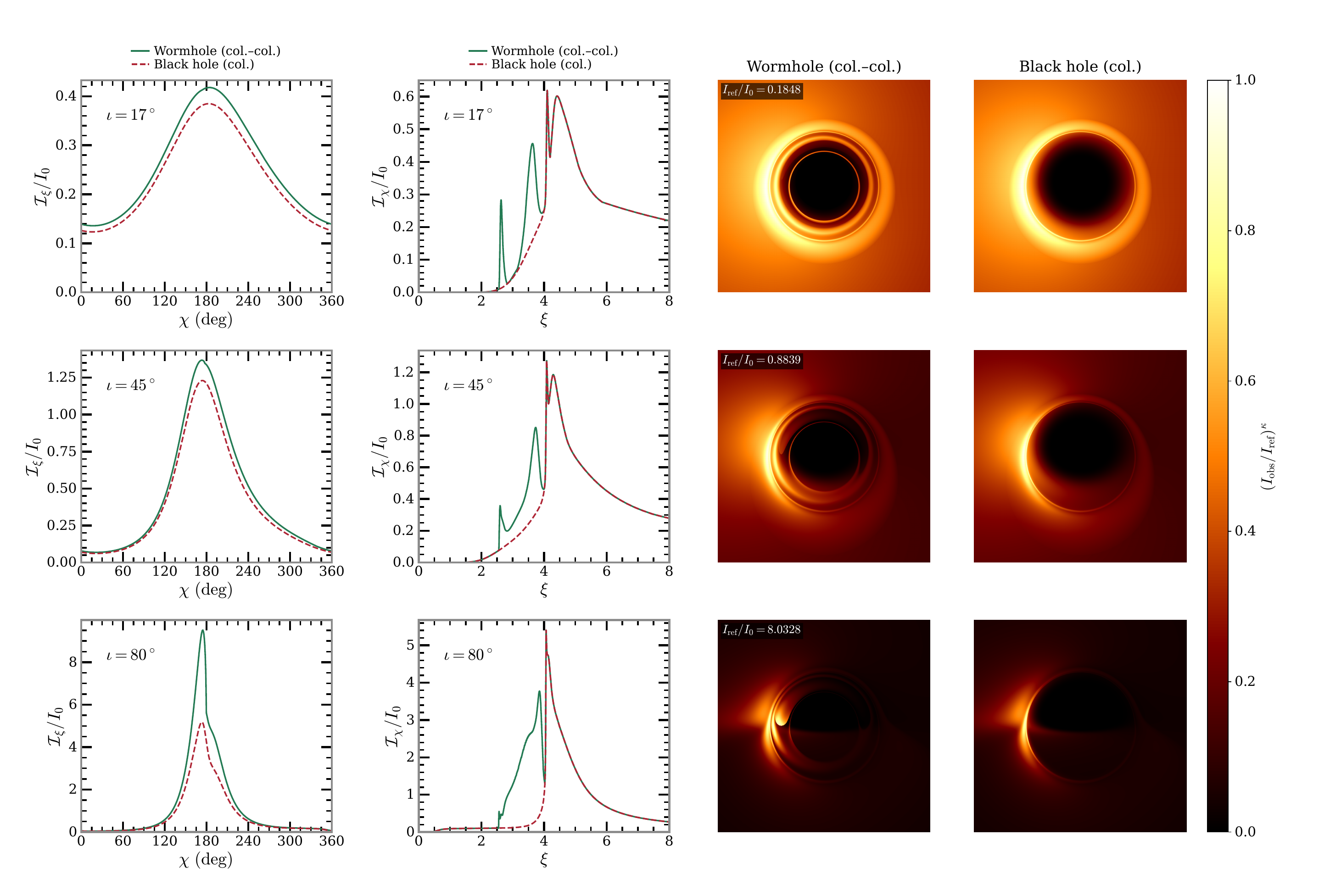}
\caption{Inclined images and integrated profiles with the emission profile $\mathcal{J}^{\rm ext}_{1}$ of Eq.~\eqref{eq:jext}, for the observer on side 1 and $b=1$, with $r_{h1}=1$, $r_{h2}=1.3$ and $a=1.4$, and for a disk on the observer's side that ends at $r=200$, in units of $\ell_{\rm EYM}$. The disk of the shell starts at the throat, $r=a$, and that of the black hole extends down to the horizon. The rows, the columns, the line styles, the window of the images, $\xi_{\max}$, $\kappa$ and the rule that fixes $I_{\rm ref}$ are those of Fig.~\ref{fig:inclinedisco}, and $I_{\rm obs}$ is again Eq.~\eqref{eq:iobs} restricted to the first three crossings. The vertical ranges of the profiles differ from row to row and from those of Figs.~\ref{fig:inclinedisco} and~\ref{fig:inclinedph}.}
\label{fig:inclinedext}
\end{minipage}
\end{figure*}

With $\mathcal{J}^{\rm ext}_{1}$ the whole retained disk emits, and the direct image fills the field of view. In the black hole of Fig.~\ref{fig:inclinedext} it supplies $82\%$, $79\%$ and $61\%$ of the area under the profiles. For $\iota=17^{\circ}$ and $45^{\circ}$ the profile $\mathcal{I}_{\chi}$ keeps the two maxima of similar height of Fig.~\ref{fig:faceonext}, at $\xi=4.10$ and $4.42$ and at $\xi=4.08$ and $4.29$, and for $\iota=80^{\circ}$ it has a single one, at $\xi=4.07$. The removal of the region $r<a$ remains without visible effect: the intensities of the two objects differ by less than $10^{-6}I_{0}$ for $\xi>\xi_{c,1}$ and by less than $10^{-4}I_{0}$ below the band.

Inside the band the shell adds the third crossings after the return, which are luminous at every azimuth and give the peaks of $\mathcal{I}_{\chi}$ at $\xi=2.63$ and $3.63$, at $\xi=2.60$ and $3.73$, and at $\xi=2.56$ and $3.85$ for the three inclinations. The second peak reaches $74\%$, $67\%$ and $70\%$ of the maximum of the profile, and these crossings supply $8.4\%$, $9.6\%$ and $16\%$ of the area under the profiles. Since the disk emits down to the throat, the second crossings after the return are luminous on the whole range of azimuths allowed by the condition $\sin\chi>0.045\cot\iota$. With a resolution of $0.5^{\circ}$ in azimuth they occupy $8.5^{\circ}\leq\chi\leq 171.5^{\circ}$, $3^{\circ}\leq\chi\leq 177^{\circ}$ and $0.5^{\circ}\leq\chi\leq 179.5^{\circ}$, in agreement with the lower limits $8.48^{\circ}$, $2.58^{\circ}$ and $0.46^{\circ}$ that follow from the minimum of $n_{2}$. They are faint at low inclination, with $0.2\%$ and $1.2\%$ of the area, and at $\iota=80^{\circ}$ they supply $16\%$, as much as the third crossings. There they form the bright patch to the left of the center, whose largest intensity, $6.0\,I_{0}$ at $\xi=3.38$ and $\chi=179^{\circ}$, is $75\%$ of the largest value of the image in the sum over three crossings, $8.1\,I_{0}$, which the two objects share and which lies next to the critical curve. The profile $\mathcal{I}_{\xi}$ of the shell reaches $9.5\,I_{0}$ at $\chi=175^{\circ}$ and falls from $8.0\,I_{0}$ to $6.1\,I_{0}$ between $\chi=178.5^{\circ}$ and $\chi=179.5^{\circ}$. The ratio between its maximum and its minimum is $239$, against $147$ for the black hole.

The crossings with $j\geq 4$ raise $\mathcal{I}_{\xi}$ of the shell by at most $3\%$, $5\%$ and $15\%$ and the area under its profiles by $3\%$, $4\%$ and $7\%$, and for the black hole the two increases stay below $1.4\%$ and $0.7\%$. The largest intensity next to $\xi_{c,1}$ depends on the number of orders retained and on the resolution, as with $\mathcal{J}^{\rm ph}_{1}$: on the same grid and with the crossings beyond the third retained it is $27.8\,I_{0}$ for the shell and $17.0\,I_{0}$ for the black hole at $\iota=80^{\circ}$. The heights of the maxima of $\mathcal{I}_{\chi}$ next to $\xi_{c,1}$ are likewise properties of the truncated sum, and so are the percentages above that refer to them.

In Figs.~\ref{fig:inclinedph} and~\ref{fig:inclinedext} the difference between the shell and the black hole is confined to the reflected band, as in the face-on images, but at high inclination it is no longer a pair of thin rings. The reflected rays carry more light than with $\mathcal{J}^{\rm isco}_{1}$, and their share increases with the inclination instead of decreasing. It is $12\%$, $18\%$ and $46\%$ of the area under the profiles for $\mathcal{J}^{\rm ph}_{1}$ and $8.6\%$, $11\%$ and $32\%$ for $\mathcal{J}^{\rm ext}_{1}$, and the flux from the field of view exceeds that of the black hole by $10\%$, $17\%$ and $68\%$ and by $5.8\%$, $8.0\%$ and $33\%$, respectively. At $\iota=80^{\circ}$ this light is concentrated on the approaching side of the image. The integrated profiles then separate the two objects: the maximum of $\mathcal{I}_{\xi}$ of the shell is $1.15$, $1.23$ and $2.09$ times that of the black hole for $\mathcal{J}^{\rm ph}_{1}$, and $1.09$, $1.11$ and $1.84$ times for $\mathcal{J}^{\rm ext}_{1}$. The azimuthal contrast is also larger. The ratio between the maximum and the minimum of $\mathcal{I}_{\xi}$ of the black hole is $3.5$, $27$ and $294$ for $\mathcal{J}^{\rm ph}_{1}$ and $3.1$, $20$ and $147$ for $\mathcal{J}^{\rm ext}_{1}$, against $3.0$, $17$ and $82$ for $\mathcal{J}^{\rm isco}_{1}$. This is consistent with the Doppler term of Eq.~\eqref{eq:gplunge}, which is proportional to $\mathcal{V}_{1}(r)\,\ell_{{\rm I},1}\,k_{\phi}$: with these profiles part of the light comes from gas between the photon sphere and the ISCO, where $\mathcal{V}_{1}$ is larger than at the ISCO. These statements refer to $b=1$, to a disk on the observer's side and to the sum over three crossings. Since the crossings with $j\geq 4$ add more light to the shell than to the black hole, the truncated sum underestimates the excess of the shell in the integrated quantities.

\section{Dependence on the nonlinearity parameter and limiting cases}\label{sec:dependence}

The four values of $b$ considered show how the nonlinearity acts on the optical scales at fixed horizon radii and throat radius. Lowering $b$ from the Einstein--Yang--Mills regime to $b=0.5$ shifts all the optical scales of an exterior inward, and the shift is larger for the smaller horizon: $\xi_{c}$ decreases by $12\%$ for $r_{h}=1$ and by $4\%$ for $r_{h}=1.3$, and the ISCO radius decreases by $23\%$ and $8\%$, respectively. Most of the variation takes place for $b\lesssim 2$; between $b=2$ and $b=100$ the critical impact parameters $\xi_{c}$ of the two exteriors change by less than $1\%$, and the lower edge of the band, $Z\,\xi_{c,2}$, by $1.5\%$. Because the two sides respond differently, the shell factor and the reflected band depend on $b$: $Z$ decreases from $0.60$ to $0.54$ and the lower edge of the band moves from $\xi=2.68$ to $\xi=2.29$ as $b$ goes from $100$ to $0.5$, while $\zeta$ changes only from $0.638$ to $0.620$ (Table~\ref{tab:optical}). The relative width of the band is thus nearly insensitive to $b$, but its position and the minimal orbit number of its rays are not.

In the limit $b\to\infty$ the exteriors become the colored black holes of Einstein--Yang--Mills theory, and the upper ends of the intervals of Table~\ref{tab:optical} represent this limit. The hairless control lies in the opposite direction: as $b$ decreases the exterior geometry approaches the Schwarzschild one on fixed radial domains~\cite{Muniz2026Colored}, and every entry of Table~\ref{tab:optical} moves toward its control value, which the bound $b\geq 0.5$ keeps out of reach. The control therefore shows what is due to the hair at fixed horizon radii: the colored shells have a wider reflected band, by $3\%$ to $9\%$ in $W$, a larger minimal orbit number, and a shell factor closer to unity, $Z$ between $0.54$ and $0.60$ against $1/2$. The relative width is the exception to the trend of Table~\ref{tab:optical} at the values of $b$ considered: the lower edge of the band decreases proportionally more than the upper edge as $b$ decreases, so that $\zeta$ moves away from its control value, $0.650$, and the excess of $W$ grows from $3\%$ at $b=100$ to $9\%$ at $b=0.5$. The comparison is made at equal horizon radii and equal throat radius, not at equal masses, since the colored exteriors are more massive than Schwarzschild black holes with the same horizon radius.

When $r_{h2}\to r_{h1}$ the shell becomes reflection-symmetric, $Z\to 1$ and $\zeta\to 1$, and the band~\eqref{eq:band} closes. The image then coincides with that of the colored black hole with the same disk, except for the light that the black hole receives from $r<a$ when the emission extends down to the horizon: inside $\xi_{c}$ the rays leave through the throat instead of ending at the horizon, and they meet no emitting matter beyond it. The lower bound $b\geq 0.5$ is inherited from the seed black holes, whose gauge sector is required to be hyperbolic over the whole exterior (Sec.~\ref{sec:background}). On the retained regions the margin is wider (Sec.~\ref{sec:shell}), so smaller values of $b$ are not excluded for the wormhole itself; they require a separate study of the exteriors and are not considered here.

\section{Conclusions}\label{sec:conclusions}

Colored black holes of logarithmic Yang--Mills theory supply exteriors in which the non-Abelian hair makes the two metric functions that govern light independent, $-g_{tt}g_{rr}=S^{2}\neq 1$, and in which the geometry is known only numerically. Joining two such exteriors with different horizon radii at a transparent throat, and treating the result as a static background for test light, we have followed how this independence propagates from the null geodesics to the image of a moving thin disk. The turning points and the critical impact parameters depend on $g_{tt}$ alone, whereas the redshift function $S$ also enters the shape of every ray and the coefficient of the logarithmic winding of rays near a photon sphere. This coefficient equals unity for Schwarzschild and lies between $1.297$ and $1.589$ in the colored exteriors, so that rays near the critical curves wind faster than in the Schwarzschild geometry, and even in units of the critical impact parameter the lensing ring and the photon ring of the disk are about two and six times wider than in the Schwarzschild control with the same horizon radii.

The throat transmits the locally measured frequency and the angular momentum of the light, so that a ray crosses it without refraction and only its asymptotic labels change, by a factor equal to the square root of the ratio of the values of $g_{tt}$ on the two faces of the throat. This factor and the two critical impact parameters decide whether the barrier of the far side sends part of the incoming light back, and exactly one of the two asymptotic observers receives such reflected rays: in all the configurations, the one on the side of the smaller horizon. The hair rescales the two potential barriers by comparable factors, so that their ratio changes little. The relative width of the reflected band, between $0.362$ and $0.380$, therefore stays close to the hairless value $0.350$ and is nearly insensitive to the nonlinearity parameter $b$, whereas the position of the band and the winding of its rays depend on $b$, mostly for $b\lesssim 2$.

The main effect of the hair is on what the reflected rays show rather than on whether they exist. In the hairless shell, as reported for asymmetric shells built from metrics with $g_{tt}g_{rr}=-1$, the rays that return through the throat meet a disk on the observer's side again at their second crossing of the equatorial plane and form a lensing band that covers most of the reflected band. In the colored shells with $b=1$, $2$ and $100$ the orbit number accumulated when a reflected ray is back at the throat exceeds three quarters across the whole band, so that no second crossing follows the return: it falls on the far side, where there is no emitting matter, or, in the upper fifth of the band, on the disk before the ray reaches the throat. The face-on image therefore has no lensing band. The returning rays can reach the disk again no earlier than their third crossing, which, where it exists, forms a photon ring group split into two pieces. For $b=0.5$ a lensing band survives, but it images only a narrow ring of the disk next to the throat. In the three colored shells for which the transfer functions were computed, $b=0.5$, $1$ and $100$, the photon ring group images the inner part of the disk over an interval of impact parameter $3.5$ to $7.3$ times wider than the photon ring does.

Because the disk lies on the observer's side, the frequency ratio of its gas is that of the black hole with the same exterior, and the shell modifies the image solely by redirecting the rays. For $b=1$ the face-on image is identical to the black-hole image outside the critical curve, and inside it the third crossings of the returning rays add two rings whose heights range from about one half of the maximum of the image to nearly the maximum itself, depending on the emission profile; the fourth crossings add a third ring of comparable intensity next to the critical curve. The center of the image is dark because the disk ends at the throat and the far side does not emit, the rays of this region escaping to the far infinity rather than being captured. The size of the central depression is therefore set by the emission and by the crossings that the rays admit: with emission confined to circular orbits outside the ISCO, the reflected rings shrink the dark area of the shell well below that of the black hole.

Inclination alters this hierarchy. The crossings that follow the return then depend on the azimuth on the image plane, and in the upper half of the image a second crossing after the return becomes possible again, so that a lensing band, absent from the face-on view of the colored shell, reappears in part of the reflected band. Whether the returning light is seen depends on the emission inside the ISCO. When only gas on circular orbits emits, the reflected rays supply a share of the intensity integrated over impact parameter and azimuth that decreases from $4.8\%$ at $17^{\circ}$ to $2.4\%$ at $80^{\circ}$, and the shell is distinguished from the black hole mainly by thin rings inside the critical curve. When the plunging gas also emits, the share grows with the inclination and reaches $46\%$ and $32\%$ at $80^{\circ}$ for the two profiles considered, while the shell collects $68\%$ and $33\%$ more flux than the black hole within the same field of view, mostly on the approaching side of the image. These values refer to $b=1$ and to the first three crossings, whose truncation underestimates the excess of the shell.

These results suggest several extensions. Emitting matter beyond the throat would carry in its frequency ratio the factor by which the throat rescales the photon energy, the square root of the ratio of the values of $g_{tt}$ on its two faces, so that the asymmetry of the shell would enter the brightness of the image as well as the paths of the rays. The disappearance of the face-on lensing band between $b=0.5$ and $b=1$ can be located by the value of $b$ at which the minimal orbit number of the returning rays at the throat reaches three quarters, and followed as a function of the ratio of the horizon radii and of the throat radius. Because the throat removes the layer next to the horizon in which the gauge sector of the seed black holes comes closest to losing hyperbolicity, stronger nonlinearity than that admitted by the seeds can be considered for the wormhole itself. Finally, a consistent description of the non-Abelian gauge-field interface at the throat remains an open problem and would provide a basis for investigating the dynamical stability of the construction.
\vspace*{0.8cm}
\section*{Data availability}

The numerical data that support the figures and the table of this article are available from the authors upon reasonable request.

\begin{acknowledgments}
Edson Otoniel would like to thank Fundação Cearense de Apoio ao Desenvolvimento Científico e Tecnológico through grant BP6-0241-00335.01.00/25. Celio R. Muniz would like to thank the Conselho Nacional de Desenvolvimento Cient\'{i}fico e Tecnol\'{o}gico (CNPq) for partial financial support, through grant 301122/2025-3.
\end{acknowledgments}

\bibliographystyle{apsrev4-2}
\bibliography{references}

\end{document}